\documentclass[a4paper,11pt]{article}
\usepackage{jheppub}
\usepackage{booktabs}
\usepackage{lineno,placeins}

\usepackage{multirow,array}
\usepackage{amsmath,amssymb}
\usepackage{graphicx}
\usepackage{color}
\usepackage{slashed}
\usepackage{footmisc}
\usepackage{comment}
\usepackage{braket}
\usepackage{colortbl}
\usepackage{orcidlink}
\usepackage{physics}
\usepackage{url}
\usepackage{placeins}

\preprint{CERN-TH-2026-323, ZU-TH 54/26}

\title{\boldmath High-Precision Finite Element Computation of Feynman Integrals}

\author[a]{Xiang Chen}
\author[b]{and Hantian Zhang}

\affiliation[a]{Physik-Institut, Universit\"{a}t Z\"{u}rich, 8057 Z\"{u}rich, Switzerland}
\affiliation[b]{Theoretical Physics Department, CERN, 1211 Geneva 23, Switzerland}

\abstract{
Following the equilibrium formulation of Feynman integrals through second-order partial differential equations~\cite{Chen:2026pyw}, 
we present a high-precision and rapidly convergent framework that combines the $hp$ finite element method~(FEM) with Robin boundary conditions and a Poisson transformation technique.
The $hp$-FEM introduces degree $p$ polynomial approximations on elements of size $h$, improving the numerical accuracy by multiple orders of magnitude and achieving exponential convergence as $p$ increases.
With the Robin boundary formulation, we unify the computation of the integrals in the interior and on the boundary of the multi-dimensional phase space, requiring input seed at only one boundary point.
As an application, we efficiently compute a family of planar three-loop four-point integrals with two off-shell final-state legs to high precision, throughout a phase space region parametrized by two dimensionless ratios of Lorentz invariants.
}

\begin{document}
\maketitle
\flushbottom

\section{Introduction}
\label{sec:introduction}

The method of first-order differential equations~(DEs) for multi-loop Feynman integrals~\cite{Kotikov:1990kg,Remiddi:1997ny,Gehrmann:1999as,Henn:2013pwa} has played a central role in the modern perturbative calculation of higher-order QCD and electroweak corrections to scattering amplitudes of crucial collider processes~\cite{Caola:2020dfu,Bargiela:2021wuy,Gehrmann:2024tds,Chicherin:2018old,Abreu:2018zmy,Badger:2019djh,Abreu:2023rco,Liu:2024ont,Chicherin:2025mvc,Henn:2024ngj,Abreu:2024fei,Henn:2025xrc,Liu:2026hdp,Chen:2026jxf,Buccioni:2026zva,Chen:2022mre,Armadillo:2022bgm,Armadillo:2024nwk,Bi:2023bnq,Davies:2026wbx}.

As particle physics enters the precision era, measurements at the High-Luminosity LHC~(HL-LHC) and at future $e^+e^-$ colliders such as FCC-ee~\cite{FCC:2025lpp} and CEPC~\cite{CEPCStudyGroup:2018ghi} call for higher-order predictions for processes with multi-particle final states.
A fully differential Monte Carlo calculation allows us to predict exclusive observables with the same event selections and fiducial cuts used in the measurement.
This requires numerical evaluations of higher-order contributions to the squared scattering amplitude across the multi-dimensional phase space.
Even when an amplitude is known analytically, it can involve complicated functions of high transcendental weight that are costly to evaluate.
In such cases one may still need to solve the underlying DEs numerically~\cite{Buccioni:2026zva}.
We therefore need efficient and high-precision methods for evaluating the multi-loop master integrals~(MIs) entering these amplitudes throughout phase space.

In the literature, one approach is to use the first-order DEs to transport the MIs from a reference point to the kinematics of each sampled event.
On a chosen path in phase space, the first-order DEs reduce to ordinary differential equations in a single variable.
The auxiliary-mass-flow method~\cite{Liu:2017jxz,Liu:2022chg,Huang:2026rjb} can supply the starting values, which \texttt{DiffExp}~\cite{Hidding:2020ytt}, \texttt{SeaSyde}~\cite{Armadillo:2022ugh} and \texttt{LINE}~\cite{Prisco:2025wqs} propagate by matching local series expansions~\cite{Lee:2017qql,Moriello:2019yhu,Fael:2021kyg}.
Related developments include DE solvers for iterated integrals in \texttt{IterInt}~\cite{Baur:2026zlw} and for MIs in Monte Carlo generators~\cite{PetitRosas:2025xhm}.
Canonical DEs can be solved numerically when their coefficients contain elliptic periods~\cite{Czakon:2026tog}.
Chebyshev polynomials also provide an efficient representation of the solution along a path. \texttt{CHESS}~\cite{Liu:2026cpf} determines the solution by imposing the DEs at Chebyshev--Lobatto nodes, and Ref.~\cite{Abreu:2026vxw} employs an adaptive Chebyshev series.

In Ref.~\cite{Chen:2026pyw} we reformulate the first-order DEs used for transport as an equilibrium problem over the multi-dimensional phase space.
The resulting second-order elliptic partial differential equations~(PDEs) with Dirichlet boundary conditions determine the MIs throughout the bounded domain of phase space from their values on the boundary.
We formulate the variational form for MIs with subsequent Galerkin discretization, and employ the finite element method~(FEM)~\cite{Courant1943,FixStrang1969,FEMbook} with polynomial approximation of degree $p=1$.

In the present work, we combine the $hp$-FEM~\cite{GuoBabuska1986a} with Robin boundary conditions and a transformation to Poisson form. On each element of size $h$ we approximate the MIs by polynomials of higher degree $p$.
If the MIs are analytic in a neighbourhood of each element, the polynomial approximation error decreases exponentially as $p$ increases~\cite{FaustmannMarcatiMelenkSchwab2023}.
The Robin formulation unifies the computation of the MIs in the bulk and on the boundary. It reduces the input needed to determine the solution throughout the domain from full Dirichlet data to the MI values at a single boundary point.
When the homogeneous solutions of the first-order DEs are known and can be easily evaluated, we can transform the elliptic PDEs for the Laurent coefficients of the MIs to Poisson form and reuse the same stiffness matrix at each order. We combine this $hp$-FEM discretization with iterative refinement of the sparse linear solves.

The paper is organized as follows.
Section~\ref{sec:second-order} reviews the equilibrium formulation and derives the Robin boundary condition and the corresponding variational forms.
Section~\ref{sec:hp-fem} gives a practical guide to the finite element discretization, from assembling the element matrices to imposing the boundary data and solving the global system.
In Section~\ref{sec:three-loop-application}, we compute a planar three-loop four-point ladder family with two off-shell legs throughout a physical region parametrized by two dimensionless ratios of Lorentz invariants.
Comparison with the known analytic solution~\cite{Long:2024bmi} confirms the high-precision results and shows that the relative errors decrease exponentially with increasing degree $p$.

\section{Second-order partial differential equations}
\label{sec:second-order}
We first review the equilibrium formulation established through the second-order PDEs in Ref.~\cite{Chen:2026pyw}, and move on to the discussion of Robin boundary conditions and their variational formulation. We then show how known homogeneous solutions of the first-order DEs can transform the elliptic PDE system into the Poisson form and simplify the computation.

\subsection{Equilibrium formulation of Feynman integrals}

We consider a vector of master integrals~(MIs) $\vec I(\mathbf{x},\epsilon)$ in a chosen basis, where $\epsilon$ is the dimensional regulator.
The $n$ independent Lorentz-invariant coordinates $\mathbf{x}=(x_1,\ldots,x_n)$ can be Mandelstam variables, squared masses or dimensionless ratios.
%
In these coordinates, with $\partial_i=\partial/\partial x_i$, the first-order DE system for the MIs read
\begin{equation}
    \partial_i\vec I(\mathbf{x},\epsilon)
    =A_i(\mathbf{x},\epsilon)\vec I(\mathbf{x},\epsilon),
    \qquad i=1,\ldots,n.
    \label{eq:first-order}
\end{equation}
Differentiating once more and summing over the $\mathbf{x}$ coordinates yields the second-order elliptic PDE system of Ref.~\cite{Chen:2026pyw},
\begin{equation}
    \begin{aligned}
        \nabla^2 \vec I
        &=M(\mathbf{x},\epsilon)\vec I,
        &\qquad
        M(\mathbf{x},\epsilon)
        &=\sum_{i=1}^{n}\bigl(\partial_i A_i+A_i^2\bigr),
    \end{aligned}
    \label{eq:second-order}
\end{equation}
where $\nabla^2=\sum_{i=1}^{n}\partial_i^2$ is the Laplacian in the chosen coordinates.
Since $M$ depends only on the first-order matrices $A_i$ and their derivatives, its construction requires no additional integration-by-parts~(IBP) reductions.

We expand the MIs in a Laurent series, $\vec I=\sum_k\epsilon^k\vec I^{(k)}$, and obtain an expanded PDE system.
For PDEs from uncoupled MIs, we can solve them once the lower-sector MIs are computed,  
while for $m$-coupled PDEs from coupled MIs, we collect them in a vector $u$ and solve for them together.
Schematically, the equations for $u$ take the form
\begin{equation}
    \nabla^2 u=Vu+f,
    \qquad
    \partial_i u=B_i u+b_i ,
    \label{eq:laurent-block}
\end{equation}
where the potential $V$ and the first-order coefficients $B_i$ are scalars in the uncoupled case and $m\times m$ matrices in the coupled case.
Previously computed Laurent coefficients, including those of lower-sector MIs, enter through the known sources $f$ and $b_i$.

As shown in Ref.~\cite{Chen:2026pyw}, the equilibrium formulation is established for the bulk of a bounded domain $\Omega$ through prescribing Dirichlet conditions on its boundary $\partial \Omega$, where we supply boundary values
$ u|_{\partial\Omega}=\gamma$.
We note that this is the simplest way to demonstrate the equilibrium picture, for which we will extend to the cases with natural Robin boundary conditions.
Appendix~A of Ref.~\cite{Chen:2026pyw} further gives an independent variational argument for the equilibrium picture.
We let $\vec I$ vary in the bulk with its physical Dirichlet values fixed on the boundary. Applying the least-squares principle for first-order systems~\cite{CaiLazarovManteuffelMcCormick1994} to the MI residuals $r_i[\vec I]=\partial_i\vec I-A_i\vec I$ gives the energy functional
\begin{equation}
    \mathcal J[\vec I]=\frac12\sum_{i=1}^n\int_\Omega r_i[\vec I]^\dagger r_i[\vec I],
\end{equation}
where $\dagger$ denotes Hermitian conjugation. The exact MIs satisfy $r_i[\vec I]=0$ in every direction and attain the global minimum $\mathcal J[\vec I]=0$.
Stationarity under variations of $\vec I$ with fixed boundary values gives
\begin{equation}
\nabla^2 \vec I=M\,\vec I+\sum_i(A_i-A_i^\dagger)\, r_i[\vec I] .
\label{eq:second-order-alter}
\end{equation}
 At the physical minimum the last term vanishes and we recover Eq.~\eqref{eq:second-order}.
For the numerical computation, one can in principle choose either Eq.~\eqref{eq:second-order} or Eq.~\eqref{eq:second-order-alter} as the starting point. However, in our implementation we observe no practical advantage of using Eq.~\eqref{eq:second-order-alter}.
Therefore, we focus on the directly constructed PDEs from Eq.~\eqref{eq:second-order} in the following.

\subsection{Robin boundary and variational formulation}

The Dirichlet boundary conditions can be relaxed to allow a natural boundary formulation, known as the Robin boundary conditions. 
Let $n_\perp^i$ denote the components of the outward unit normal $\mathbf n$ to $\partial\Omega$.
Projecting the first-order system in Eq.~\eqref{eq:laurent-block} onto $\mathbf n$ gives the Robin condition
\begin{equation}
    \begin{aligned}
        \partial_{\mathbf n} u&=B_{\mathbf n}u+b_{\mathbf n},
        &\qquad \partial_{\mathbf n}&=\mathbf n\cdot\nabla,\\
        B_{\mathbf n}&=\sum_{i=1}^{n} {n_\perp^i} B_i,
        & b_{\mathbf n}&=\sum_{i=1}^{n} {n_\perp^i} b_i.
    \end{aligned}
    \label{eq:robin}
\end{equation}
The first-order matrices determine $B_{\mathbf n}$, and the previously computed Laurent coefficients enter $b_{\mathbf n}$ on the boundary.
Eq.~\eqref{eq:robin} thus gives the normal derivative in terms of the boundary value of $u$, which is itself an unknown in the global solve.
With the Robin boundary conditions and the bulk PDE in Eq.~\eqref{eq:laurent-block}, the computation of MIs in the bulk and on the boundary is unified such that only a seed at a single boundary point is sufficient to determine the entire solution over the domain $\Omega$.

Now we move to derive the variational form, also known as the weak form, for the resulting Robin-PDE system.
In a variational formulation, a Robin condition enters through the surface term produced by integration by parts~\cite{Courant1943}. Multiplying the bulk PDE $\nabla^2u=Vu+f$ by a test function $v^\dagger$ and integrating by parts over $\Omega$ gives
\begin{equation}
    \int_\Omega v^\dagger \, \nabla \cdot \nabla \, u 
     =-\int_\Omega \nabla v^\dagger \cdot \nabla  u 
       +\int_{\partial\Omega} v^\dagger \, \mathbf{n} \cdot \nabla u ,
       \label{eq:weak-ibp}
\end{equation}
yielding a volume term with one derivative on each of $u$ and $v$ and a surface term involving the normal derivative $\partial_{\mathbf n} u$.
We take $u,v\in H^1(\Omega;\mathbb C^{m})$, meaning that the functions and their first derivatives are square integrable,
and denote the Dirichlet and Robin portions of $\partial\Omega$ by $\partial\Omega_D$ and $\partial\Omega_R$, respectively.
On $\partial\Omega_D$ we prescribe $u=\gamma$ and take $v=0$, so this part of the surface integral vanishes.
On $\partial\Omega_R$ we substitute Eq.~\eqref{eq:robin} for the normal derivative. 
For every such PDE we obtain
\begin{equation}
    \begin{aligned}
        -\int_\Omega
           \nabla v^\dagger\cdot \nabla u
        -\int_\Omega v^\dagger Vu
        +\int_{\partial\Omega_R}v^\dagger B_{\mathbf n}u
        &=
        \int_\Omega v^\dagger f
        -\int_{\partial\Omega_R}v^\dagger b_{\mathbf n},
    \end{aligned}
    \label{eq:weak-form}
\end{equation}
where the left-hand side contains symmetric bilinears in $(u,v)$, yielding symmetric matrices in the FEM computation for uncoupled MIs in the physical region with real-valued masses.
For Dirichlet data on the entire boundary, $\partial\Omega_R=\varnothing$ and we recover the variational form of Ref.~\cite{Chen:2026pyw}.
In our Robin calculations we apply Eq.~\eqref{eq:robin} on the entire boundary, $\partial\Omega_R=\partial\Omega$. In the assembled FEM system, we prescribe the seed values as Dirichlet data at a single boundary node and solve for the field values at all other nodes.
The Robin terms on both sides of Eq.~\eqref{eq:weak-form} are integrated only over boundary faces and therefore require far fewer quadrature evaluations than the volume terms in the FEM computation.

A second variational form can be equally derived in an implicit way, i.e. without explicit evaluation of the second derivative. Recall the first-order equation $\partial_i u =(B_i u+b_i)$, the equivalent way of writing the same bulk PDE in Eq.~\eqref{eq:laurent-block} is
\begin{equation}
   \nabla^2u = \sum_{i=1}^n\partial_i(B_i u+b_i)
\end{equation}
Multiplying by the test function $v^\dagger$ and performing the integration by parts with Eq.~\eqref{eq:weak-ibp} on both sides of the equation, we obtain
\begin{equation}
    -\int_\Omega\nabla v^\dagger\cdot\nabla u
    +\sum_{i=1}^n\int_\Omega(\partial_i v^\dagger)B_i u
    =-\sum_{i=1}^n\int_\Omega(\partial_i v^\dagger)b_i ,
    \label{eq:weak-flux}
\end{equation}
where we have used Eq.~\eqref{eq:robin} to cancel the surface contribution
$\int_{\partial\Omega_R} v^\dagger(\partial_{\mathbf n}u-B_{\mathbf n}u-b_{\mathbf n})$.
Since the test function is unrestricted on $\partial\Omega_R$, the Robin condition,
which sets the normal component of the first-order residual to zero,
is the natural boundary condition of Eq.~\eqref{eq:weak-flux}.

We note that both variational forms are equivalent for the exact MIs, although they lead to different systems after FEM discretizations.
For the system in Eq.~\eqref{eq:laurent-block}, we favor the second variational form for Robin boundary data because it requires only volume integrals. For Dirichlet boundary data we favor the first form for its symmetric matrix in the uncoupled case.

\subsection{Transformation to Poisson form}
\label{sec:poisson}

When the homogeneous solutions of the first-order equations in Eq.~\eqref{eq:laurent-block} are known, we can transform the second-order equation into Poisson form. This uses the classical method of variation of constants, which is familiar from analytic calculations of Feynman integrals~\cite{Remiddi:1997ny,Laporta:2004rb,Argeri:2014qva}.
Let $H$ be an invertible solution of the homogeneous system
$\partial_i H=B_iH$. Substituting $u=Hz$ into the first-order equations
$\partial_i u=B_i u+b_i$ gives
\begin{equation}
    \partial_i z=H^{-1}b_i .
    \label{eq:poisson-factor}
\end{equation}
The term $B_i u$ cancels when we differentiate $Hz$, so the derivative of $z$ depends only on known sources and homogeneous solutions. On $\partial\Omega_R$ the Robin condition becomes a prescribed normal derivative, $\partial_{\mathbf n}z=H^{-1}b_{\mathbf n}$, and on $\partial\Omega_D$ we prescribe $z=H^{-1}\gamma$ for Dirichlet values.
%
Following the same procedure discussed before, we can construct the Poisson equation and its second variational form
\begin{equation}
    \nabla^2 z=\sum_{i=1}^n\partial_i(H^{-1}b_i),\qquad
    \int_\Omega\nabla v^\dagger\cdot\nabla z
        =\sum_{i=1}^n\int_\Omega(\partial_i v^\dagger)H^{-1}b_i ,
    \label{eq:poisson-weak}
\end{equation}
where the left-hand side contains only the Laplacian, so the FEM computation can use a common stiffness matrix on a fixed mesh.
We note that when the geometry underlying the coupled DEs gets more complicated, 
the numerical evaluation of the homogeneous solution matrix $H$ and its inverse can be computationally nontrivial in a non-canonical basis.
Whether the gain from the simpler Poisson solve
outweighs the cost of evaluating complicated homogeneous solutions throughout the domain merits
further dedicated investigation.

\section{Finite element computation: a practical guide}
\label{sec:hp-fem}
In this section, we provide a brief practical guide of the FEM computation, including the discretization of the variational forms and polynomial approximations, 
and the boundary condition assignment and the global solve.

\subsection{Polynomial approximation and element matrices}
\label{sec:poly-approx}

We now discretize the variational forms
using the FEM.
We partition the bounded domain $\Omega$ into a mesh $\mathcal M$ of
$n$-dimensional simplices, called elements.
Each $n$-simplex has $n+1$ vertices, and in two dimensions it is a triangle and in three dimensions a tetrahedron.
An affine map, a linear transformation followed by a translation, takes a single reference simplex to each element of the mesh.
The elements match along their common faces, and the exterior faces are $(n-1)$-dimensional simplices.
We employ the $hp$-FEM on a mesh of typical element size $h$.
On each element, we approximate each solution component by a polynomial of total degree up to $p$.
The polynomial approximation is continuous across element interfaces,
but its normal derivative may jump.
We can refine the approximation by reducing $h$ or by increasing $p$
on the same mesh.

We use real nodal basis functions $\{\phi_a\}_{a=1}^N$ associated with the mesh nodes $\mathbf{x}_a$ with $N$ nodes in total.
Each function equals one at its own node and zero at the others, $\phi_a(\mathbf{x}_b)=\delta_{ab}$.
For brevity, we refer to the $m$ Laurent coefficient functions of the MIs
that we solve for together as a block of $m$ fields.
In the FEM computation, we continue to use $u$ for the polynomial
approximation to this block. Its expansion in the nodal basis is
\begin{equation}
    u(\mathbf{x})=\sum_{a=1}^N\phi_a(\mathbf{x})U_a,
    \qquad U_a\in\mathbb C^{m}.
    \label{eq:hp-expansion}
\end{equation}
At node $\mathbf{x}_a$, the expansion gives $u(\mathbf{x}_a)=U_a$. The degrees of freedom are therefore the values of the $m$ fields at the mesh nodes.

An $n$-simplex can be equipped with $n+1$ barycentric functions $\lambda_j(\mathbf{x})$, one for each vertex $\mathbf z_j$, $j=1,\ldots,n+1$.
Each $\lambda_j$ is affine and equals one at $\mathbf z_j$ and zero at the other vertices. These functions satisfy $\sum_j\lambda_j(\mathbf{x})=1$ and $\mathbf{x}=\sum_j\lambda_j(\mathbf{x})\mathbf z_j$.
For $p=1$, the barycentric functions interpolate each field linearly from its values at the vertices.
For $p=2$, we also use its value at the midpoint of each edge.
On a triangle, for example, the three vertex values and the three midpoint values determine the quadratic polynomial throughout the triangle.
On an $n$-simplex, the values at the $\binom{n+p}{n}$ nodes of the equally spaced degree-$p$ grid uniquely determine the polynomial~\cite{Silvester1970}. On a shared face, the neighbouring elements use the same nodal values and hence give the same polynomial everywhere on that face.

In the Galerkin method, we insert the nodal expansion~\eqref{eq:hp-expansion} into the variational form and use the same nodal basis for testing, taking $\phi_a$ at each free node $a$. 
Collecting the $m$ equations at node $a$ into one vector equation gives
\begin{equation}
    \sum_{b=1}^N K_{ab}U_b=\ell_a.
    \label{eq:fem-system}
\end{equation}
For a block of $m$ fields, $K_{ab}$ is an $m\times m$ matrix. Its columns correspond to the field values at node $b$, and its rows to the equations tested at node $a$. Couplings between different fields enter through the off-diagonal entries of $V$ and $B_{\mathbf n}$ in the first variational form, or of $B_i$ in the second. The load $\ell_a$ has one entry per field. For a single field, $K_{ab}$ and $\ell_a$ are scalars. An explicit two-field coupled example is given in Ref.~\cite{Chen:2026pyw}.

In the first variational form~\eqref{eq:weak-form}, the stiffness, potential and Robin terms give
\begin{equation}
    \begin{aligned}
        S_{ab}&=\int_\Omega \nabla\phi_a\cdot\nabla\phi_b, &
        P_{ab}&=\int_\Omega \phi_a\phi_b\,V, &
        R_{ab}&=\int_{\partial\Omega_R}\phi_a\phi_b\,B_{\mathbf n}.
    \end{aligned}
    \label{eq:fem-matrices}
\end{equation}
The stiffness entry $S_{ab}$ is the same scalar for each field. With $\mathbf 1_m$ the identity in the space of fields, the matrix and load in Eq.~\eqref{eq:fem-system} are
\begin{equation}
    K_{ab}=-S_{ab}\mathbf 1_m-P_{ab}+R_{ab},\qquad
    \ell_a=\int_\Omega\phi_a f-\int_{\partial\Omega_R}\phi_a b_{\mathbf n}.
    \label{eq:fem-loads}
\end{equation}
The nodal basis functions are real, so complex conjugation of the test function leaves them unchanged.

In the second variational form~\eqref{eq:weak-flux}, a derivative acts on the test function in both terms that come from the first-order DE. This gives
\begin{equation}
    \begin{aligned}
        K_{ab}&=-S_{ab}\mathbf 1_m+D_{ab}, &
        D_{ab}&=\sum_{i=1}^n\int_\Omega(\partial_i\phi_a)\,\phi_b B_i,\\
        \ell_a&=-\sum_{i=1}^n\int_\Omega(\partial_i\phi_a)\, b_i .
    \end{aligned}
    \label{eq:fem-second-system}
\end{equation}
In the Robin calculations reported here, we prescribe the field values at a single boundary node. If values are known at other boundary nodes, we may prescribe them as additional seeds in the same formulation. At the unseeded boundary nodes the second variational form uses the same volume integrals as in the interior, since the Robin condition cancels the surface term in Eq.~\eqref{eq:weak-flux}.

Both variational forms give a sparse matrix $K$, since $K_{ab}$ can be nonzero only when nodes $a$ and $b$ belong to a common element of $\mathcal M$. For an uncoupled MI the first form gives $K_{ab}=K_{ba}$. In the second form the derivative in $D_{ab}$ acts only on $\phi_a$, so this symmetry generally no longer holds.

We assemble the matrix and load by integrating on each element and adding its contributions at the corresponding mesh nodes. To choose a quadrature rule, we count the polynomial degree of the integrand. Both basis functions in a matrix entry have degree at most $p$, so their product has degree at most $2p$. Each derivative acting on a basis function lowers this bound by one. On an affine simplex $\mathcal S$, the stiffness integrand $\nabla\phi_a\cdot\nabla\phi_b$ thus has degree at most $2p-2$. For example, it is constant for linear elements ($p=1$) and at most quadratic for quadratic elements ($p=2$). A rule exact through degree $2p-2$ therefore integrates the stiffness term exactly. Equivalently, one can integrate the stiffness term analytically by expanding it in the barycentric functions and using the simplex integration formula~\cite{Silvester1970},
\begin{equation}
    \int_{\mathcal S} \prod_{j=1}^{n+1}\lambda_j^{m_j}
    = n!\,| \mathcal S |\,\frac{\prod_{j=1}^{n+1}m_j!}
                       {\bigl(n+\sum_{j=1}^{n+1}m_j\bigr)!},
    \qquad m_j\in\mathbb N_0,
    \label{eq:barycentric-moment}
\end{equation}
where $|\mathcal S|$ is the $n$-dimensional volume of $\mathcal S$.

For the remaining terms we use Gaussian quadrature, a weighted sum of integrand values on each element. A rule on the simplex can be constructed from one-dimensional Gaussian rules. The Duffy map takes the product grid to the simplex~\cite{Duffy1982,Ainsworth2011}. In our Gauss--Legendre rule we multiply the product weights by the Jacobian of this map. The one-dimensional nodes and weights can be computed by the Golub--Welsch algorithm~\cite{GolubWelsch1969}. To form a source at one of these points, we first interpolate the previously computed fields from their nodal values using Eq.~\eqref{eq:hp-expansion} and combine them with the known DE coefficients. In the first variational form, the load integrands are $\phi_a f$ in the volume and $-\phi_a b_{\mathbf n}$ on $\partial\Omega_R$. The second form has only the volume load, with integrand $-\sum_{i=1}^n(\partial_i\phi_a)b_i$, as in Eq.~\eqref{eq:fem-second-system}.

Both forms approximate $u$ with the same degree $p$. The potential and Robin matrices in the first form contain the product $\phi_a\phi_b$, of degree at most $2p$. In the second form only one basis function is differentiated, so $(\partial_i\phi_a)\phi_b$ has degree at most $2p-1$. Here the derivative acts on a known basis polynomial and is evaluated exactly. The same degree bounds apply to a load term containing a previously computed degree-$p$ field when its coefficient is constant. In practice the DE coefficients depend on the kinematic variables, so the full integrands need not be polynomials. To check the sensitivity of the computed MIs to quadrature, we can increase the integration order while keeping the mesh and $p$ fixed. 

\subsection{Boundary data and global solve}

To impose the boundary data for a block of $m$ fields, we divide the nodes of the system $KU=\ell$ into the prescribed set $C$ and the free set $F$.
If the mesh has $N_{\partial\Omega}$ boundary nodes, full Dirichlet data fix $mN_{\partial\Omega}$ values, determining the polynomial on every boundary face. With one Robin seed we prescribe the $m$ values at that node, and the other $N_{\partial\Omega}-1$ boundary nodes and all interior nodes belong to $F$.

Writing the prescribed values as $g_C$, we replace the corresponding rows by $U_C=g_C$. The full system is
\begin{equation}
        \begin{pmatrix}
            \mathbf 1_C & 0\\
            K_{FC} & K_{FF}
        \end{pmatrix}
        \begin{pmatrix}U_C\\U_F\end{pmatrix}
        =\begin{pmatrix}g_C\\\ell_F\end{pmatrix},
\end{equation}
and its reduced form is
\begin{equation}
        U_C=g_C,
        \qquad K_{FF}U_F=\ell_F-K_{FC}g_C.
    \label{eq:constraint-elimination}
\end{equation}
Here $\mathbf 1_C$ is the identity on the prescribed values. To illustrate the two matrices, label the free nodes $f_1,\ldots,f_s$ and the prescribed nodes $c_1,\ldots,c_t$. In the node notation of Eq.~\eqref{eq:fem-system},
\begin{equation}
\begin{aligned}
 K_{FF}&=\begin{pmatrix}
 K_{f_1f_1}&\cdots&K_{f_1f_s}\\
 \vdots&\ddots&\vdots\\
 K_{f_sf_1}&\cdots&K_{f_sf_s}
 \end{pmatrix},\qquad
 K_{FC}=\begin{pmatrix}
 K_{f_1c_1}&\cdots&K_{f_1c_t}\\
 \vdots&\ddots&\vdots\\
 K_{f_sc_1}&\cdots&K_{f_sc_t}
 \end{pmatrix}.
\end{aligned}
\label{eq:coupled-restricted-matrices}
\end{equation}
Each displayed entry is an $m\times m$ block. For a single seed, $K_{FC}$ has just one column of blocks, and $K_{FC}g_C$ supplies the seed contribution to the equations at the free nodes. Additional boundary seeds can be imposed by moving their nodes from $F$ to $C$ and adding their values to $g_C$. A seed placed at a mesh vertex remains prescribed when $p$ increases. The Robin condition still determines the unseeded boundary values together with the interior solution.
Solving the sparse linear system in Eq.~\eqref{eq:constraint-elimination} gives the initial nodal solution $U^{[0]}$.

\paragraph{Iterative refinement.}
Iterative refinement can improve the accuracy of the discrete solution by using its residual to compute a correction~\cite{FoxHuskeyWilkinson1948,Skeel1980}. Let $U^{[k]}$ be the nodal values after $k$ corrections, with $U_C^{[k]}=g_C$ throughout. The exact discrete solution $U^\star$ satisfies $K_{FF}U_F^\star=\ell_F-K_{FC}g_C$ by Eq.~\eqref{eq:constraint-elimination}. Subtracting $K_{FF}U_F^{[k]}$ from both sides gives the residual on the free nodes,
\begin{equation}
    r_F^{[k]}=\ell_F-K_{FC}g_C-K_{FF}U_F^{[k]}
             =K_{FF}\bigl(U_F^\star-U_F^{[k]}\bigr).
\end{equation}
For each refinement, we solve a linear system with the same matrix $K_{FF}$ and the residual as its right-hand side, then update the nodal values,
\begin{equation}
    K_{FF}\,\delta U_F^{[k]}=r_F^{[k]},\qquad
    \delta U_C^{[k]}=0,\qquad
    U^{[k+1]}=U^{[k]}+\delta U^{[k]} .
    \label{eq:residual-increment}
\end{equation}
An exact solution of the correction equation in exact arithmetic would recover $U^\star$ in one step. In floating-point arithmetic we can evaluate the residual again with the updated field and repeat the refinement.

Once the nodal values are known, Eq.~\eqref{eq:hp-expansion} gives the solution at any kinematic point from the nodes of the element containing it. When an analytic reference is unavailable, we can check convergence by comparing the values at common kinematic points as we refine the mesh or increase $p$ on a fixed mesh.

\section{Application to off-shell three-loop four-point integrals}
\label{sec:three-loop-application}

\subsection{Integral family and numerical setup}
\label{sec:mesh}

\begin{figure}[t]
    \centering
    \includegraphics[height=4.3cm]{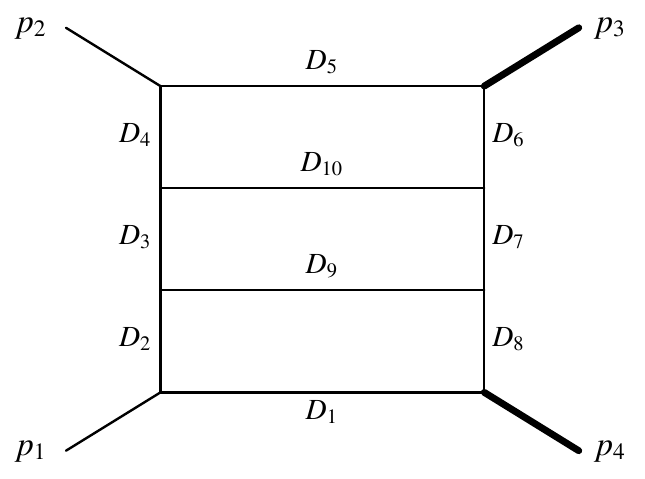}
    \caption{The ladder integral $I_{\mathrm L}$. The thick external legs have virtuality $m^2$. The thin external legs and all ten internal propagators are massless.}
    \label{fig:ladder-integral}
\end{figure}

We consider the planar three-loop four-point ladder integral $I_{\mathrm L}$ in Fig.~\ref{fig:ladder-integral} with two off-shell legs. 
We take all momenta incoming, with $\sum_{i=1}^4p_i=0$, $p_1^2=p_2^2=0$ and $p_3^2=p_4^2=m^2$, and the Mandelstam variables are $s=(p_1+p_2)^2$ and $t=(p_1+p_4)^2$. 
The family contributes to the virtual N$^3$LO QCD corrections to diboson production at the LHC. The physical-region solution in terms of multiple polylogarithms~\cite{Long:2024bmi} provides an independent reference for testing the numerical accuracy.

With loop momenta $\ell_1,\ell_2,\ell_3$, the inverse propagators in the routing of Ref.~\cite{Long:2024bmi} are
\begin{equation}
\begin{aligned}
 \big\{D_1, D_2,D_3,D_4, D_5 \big\}    &= \big\{\ell_1^2, (\ell_1+p_1)^2,(\ell_2+p_1)^2,(\ell_3+p_1)^2,(\ell_3+p_1+p_2)^2\big\},\\
 \big\{D_6, D_7, D_8,D_9,D_{10} \big\}   &= \big\{(\ell_3-p_4)^2, (\ell_2-p_4)^2, (\ell_1-p_4)^2, (\ell_1-\ell_2)^2,(\ell_2-\ell_3)^2\big\}.
\end{aligned}
\label{eq:ladder-propagators}
\end{equation}
The three top-sector MIs $T_{82}$, $T_{83}$ and $T_{84}$ each contain all ten propagators to unit power. Their numerators are $1$, $(\ell_1+p_1+p_2)^2$ and $(\ell_2+p_1+p_2)^2$, respectively.
We work in the non-canonical $T$ basis of Ref.~\cite{Long:2024bmi} and transform the first-order DEs for its 84 MIs from $(x,y)$ to the dimensionless invariants $\hat{s}=s/m^2=(1+x)^2/x$ and $\hat{t}=t/m^2=y$ before constructing the second-order PDEs. We write the Laurent expansion as
\begin{equation}
  T_j=\sum_{k=-6}^{k_{\rm max}}\epsilon^k\,T_j^{(k)}(\hat{s},\hat{t})\,,\qquad j=1,\ldots,84\,.
\end{equation}
For the three top-sector MIs we retain every order from $k=-6$ through the finite part $T_j^{(0)}$. The equations and boundary data determine which pole coefficients vanish during the solve. Computing the finite parts of all 84 MIs requires some lower-sector coefficients through $k=2$, giving 524 Laurent coefficients in total.

We use the same $T$ basis throughout. In the original form we solve directly for the Laurent coefficients $u$, and in the Poisson form we solve for $z=H^{-1}u$ as discussed in Section~\ref{sec:poisson}.
 In this basis the off-diagonal couplings among $T_{82}$, $T_{83}$ and $T_{84}$ are proportional to $\epsilon$. In the first-order equation for $T_j^{(k)}$, the other top-sector MIs therefore enter the source through their coefficients at order $k-1$. The lower-sector contributions also enter the source, leaving a diagonal homogeneous system at order $k$. Thus, in both the original and Poisson forms, each of the three top-sector coefficients at order $k$ is obtained from a scalar FEM solve.\footnote{For the massless two-loop nonplanar double box of Ref.~\cite{Chen:2026pyw}, we solved the coupled top-sector integral pair at each Laurent order using Robin conditions and a single seed, reproducing both reference values.}
For each $T_j$, the diagonal DE coefficients at order $\epsilon^0$ are logarithmic derivatives of its scalar homogeneous solution $H_j$. The three top-sector solutions are rational in $(\hat{s},\hat{t})$. Some lower-sector solutions also involve the threshold square root $\sqrt{\hat{s}(\hat{s}-4)}=(1-x^2)/x$ on the physical branch $0<x<1$~\cite{Long:2024bmi}, so all $H_j$ are rational in $(x,y)$.\footnote{\samepage{A more involved example is the nonplanar two-loop crossed box with seven equal-mass propagators and massless external legs. Its Baikov maximal cut defines the genus-two curve $y^2=P_6$ of Ref.~\cite{Marzucca:2023gto}.
For the corresponding nonplanar families of Ref.~\cite{Davies:2025wke}, we obtained analytic representations by solving the DEs with the high-energy boundary data computed in that work with \texttt{AsyInt}~\cite{Zhang:2024fcu}.
In the non-canonical basis used for these families, four independent periods of this curve enter the homogeneous solution matrix $H$ of top-sector integrals.
Whether the Poisson form offsets the cost of evaluating $H^{-1}$ at the mesh quadrature points requires further study.
}}
The multiple polylogarithms in the MIs arise from iterated integration of the source terms. The same $H_j$ thus gives the Poisson transformation at every Laurent order of $T_j$. To recover $T_j^{(k)}$ at a phase-space point $\hat{p} = (\hat{s}_p,\hat{t}_p)$, we multiply the interpolated Poisson field for that coefficient by $H_j(\hat{p})$.

\begin{figure}[t]
    \centering
    \includegraphics[width=\linewidth]{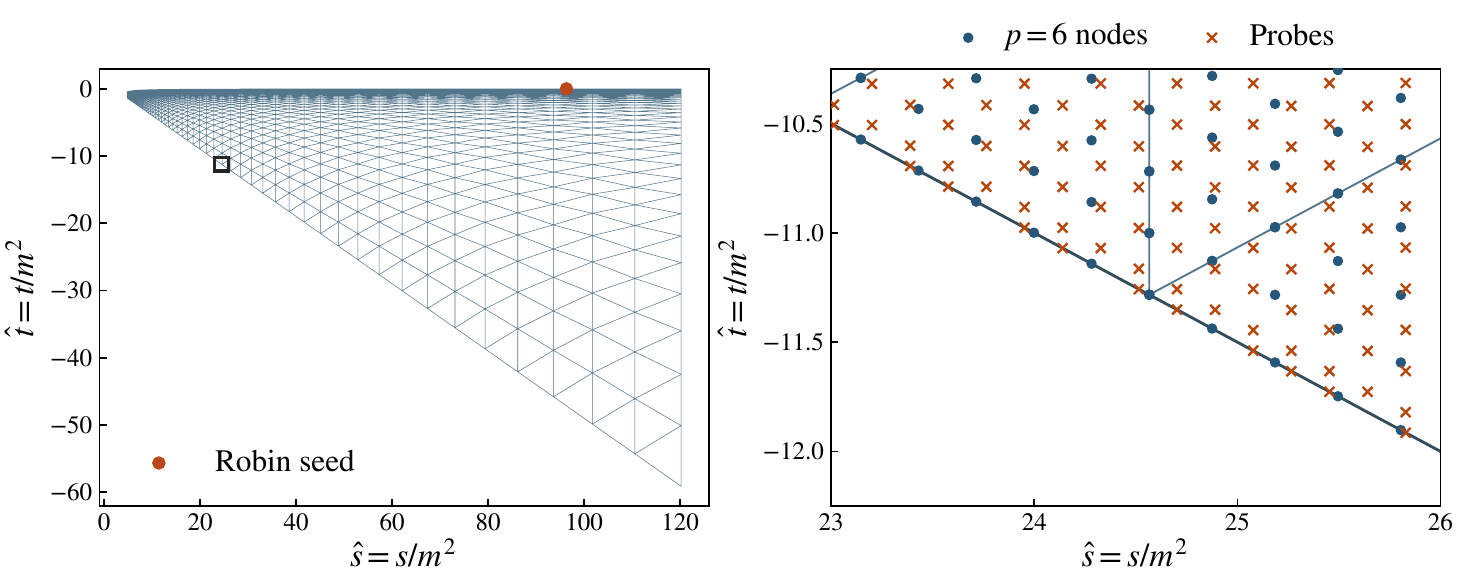}
    \caption{The left panel shows the mesh $\mathcal M_{01}$ in the invariant plane, with the single Robin seed on the upper boundary set by the $p_T$ cut. The lower boundary corresponds to central scattering. The right panel enlarges the boxed region along the central-scattering boundary. The dots mark the $p=6$ FEM nodes, and the crosses mark the independent probe points where we test the interpolated MIs.}
    \label{fig:ladder-mesh}
\end{figure}

We construct the meshes in the $(\hat{s},\hat{t})$ plane for $m=91.2$~GeV, $200~\mathrm{GeV}\leq\sqrt{s}\leq1~\mathrm{TeV}$ and $p_T\geq10$~GeV. We take the forward hemisphere, $\hat{t}\geq 1-\hat{s}/2$, so that at each energy the mesh extends from central scattering to the $p_T$ cut, as shown in Fig.~\ref{fig:ladder-mesh}.
The straight edges of the mesh approximate the $p_T$ cut from within the selected region.
We use four meshes of increasing resolution, $\mathcal M_{01}$ through $\mathcal M_{04}$. Table~\ref{tab:triangle-nodes} gives the total node count $N$ per scalar field for degrees $p=1,\ldots,6$. It counts each shared node once and includes the boundary nodes. At $p=6$ the four meshes have 79,993, 199,993, 400,012 and 600,013 nodes, respectively, of which 1,152, 1,824, 2,586 and 3,168 lie on the boundary.

In the original form we use the first variational form~\eqref{eq:weak-form} with Dirichlet data prescribed at every boundary node. For the Robin calculation we use the second variational form~\eqref{eq:weak-flux} and prescribe the Laurent coefficients at a single node on the polygonal $p_T$ cut near $\sqrt{s}=895$~GeV. This node, marked in Fig.~\ref{fig:ladder-mesh} for $\mathcal M_{01}$, serves as the seed for all fields on its mesh. In the Poisson form we use Eq.~\eqref{eq:poisson-weak} with either boundary prescription.
We note that the Robin formulation also allows several boundary seeds. We tested ten seeds on $\mathcal M_{01}$ at $p=6$ and found that one seed gave comparable accuracy in both the original and Poisson forms. We therefore report the single-seed results in the followings.

\begin{table}[t]
    \centering
    \small
    \begin{tabular}{@{}c c c c l@{}}
        \toprule
            & \multicolumn{3}{c}{One triangle} & Whole mesh \\
        \cmidrule(lr){2-4}\cmidrule(l){5-5}
        $p$ & Per edge & Interior & Total & $N$ \\
        \midrule
        1 & 0 &  0 &  3 & $N_{\rm v}$ \\
        2 & 1 &  0 &  6 & $N_{\rm v}+N_{\rm e}$ \\
        3 & 2 &  1 & 10 & $N_{\rm v}+2N_{\rm e}+N_{\rm t}$ \\
        4 & 3 &  3 & 15 & $N_{\rm v}+3N_{\rm e}+3N_{\rm t}$ \\
        5 & 4 &  6 & 21 & $N_{\rm v}+4N_{\rm e}+6N_{\rm t}$ \\
        6 & 5 & 10 & 28 & $N_{\rm v}+5N_{\rm e}+10N_{\rm t}$ \\
        \bottomrule
    \end{tabular}
    \caption{Nodes for one scalar field. The per-edge count excludes endpoints and the triangle total includes all three vertices. The mesh has $N_{\rm v}$ vertices, $N_{\rm e}$ distinct edges and $N_{\rm t}$ triangles.}
    \label{tab:triangle-nodes}
\end{table}

\begin{table}[t]
    \centering
    \small
    \begin{tabular}{@{}c cc cc cc@{}}
        \toprule
            & \multicolumn{4}{c}{Per triangle} & \multicolumn{2}{c}{Per boundary edge} \\
        \cmidrule(lr){2-5}\cmidrule(l){6-7}
            & \multicolumn{2}{c}{Stiffness $S$} & \multicolumn{2}{c}{$P$, $D$ and volume load} & \multicolumn{2}{c}{Robin matrix and load} \\
        \cmidrule(lr){2-3}\cmidrule(lr){4-5}\cmidrule(l){6-7}
        $p$ & Points & Exact degree & Points & Exact degree & Points & Exact degree \\
        \midrule
        1 &  1 &  1 &  7 &  5 &  8 & 15 \\
        2 &  4 &  2 & 16 &  6 &  8 & 15 \\
        3 &  9 &  4 & 25 &  8 &  8 & 15 \\
        4 & 16 &  6 & 36 & 10 &  8 & 15 \\
        5 & 25 &  8 & 49 & 12 &  8 & 15 \\
        6 & 36 & 10 & 64 & 14 & 12 & 23 \\
        \bottomrule
    \end{tabular}
    \caption{Quadrature rules for triangle and edge assembly. A rule of exact degree $k$ integrates every polynomial of total degree up to $k$ exactly. Both forms use the same rule for their respective matrices $P$ and $D$ and for their volume loads. For completeness, the last two columns list the edge rules supported for the explicit Robin terms of Eq.~\eqref{eq:weak-form}. The three-loop calculations use only the triangle rules.}
    \label{tab:triangle-quadrature}
\end{table}

The quadrature rules used for assembly are listed in Table~\ref{tab:triangle-quadrature}. At $p=1$ the stiffness integrand is constant and we evaluate it at the centroid. For the other volume terms we use a symmetric seven-point rule exact through degree five~\cite{HammerMarloweStroud1956}. For $p\geq2$ we use an $n_q\times n_q$ product rule on the unit square $[0,1]^2$, where $n_q$ is the number of Gauss--Legendre points in one dimension for the term being integrated. 
The Duffy transformation maps this product rule to the reference triangle, giving a quadrature rule exact for polynomials of total degree up to $2n_q-2$.
Thus $n_q=p$ integrates the stiffness exactly, as does the barycentric formula~\eqref{eq:barycentric-moment}. We use $n_q=p+2$ for $P$ or $D$ and for the corresponding volume load, which sample kinematic coefficients and previously computed fields. In particular, at $p=6$ we use 36 stiffness points and 64 load points per triangle. On a boundary edge the one-dimensional rule with $n_q$ points is exact through degree $2n_q-1$. In the three-loop application we use the first variational form~\eqref{eq:weak-form} only with full Dirichlet data, so the test function vanishes on the boundary. Both the second variational form~\eqref{eq:weak-flux} and the Poisson form~\eqref{eq:poisson-weak} contain only volume integrals.

The physical-region solution of Ref.~\cite{Long:2024bmi} supplies the Dirichlet boundary values, the values at the Robin seed, and the reference values for the accuracy test. We tabulate these values to 30 significant digits. On each mesh we use the same $10^5$ probes for all polynomial degrees and boundary prescriptions. The sample comprises 99,000 interior points and 1,000 boundary points and includes points between FEM nodes, as shown in Fig.~\ref{fig:ladder-mesh}.
For each probe $\hat{p}_a$, we evaluate Eq.~\eqref{eq:hp-expansion} in a triangle containing it, using the corresponding barycentric functions $\lambda_j(\hat{p}_a)$.5
Let $T_j^{(0)}$ be the finite part of FEM solutions and $T_{j,\mathrm{ref}}^{(0)}$ its analytic reference. We define the pointwise error and the two measures used in the mesh comparisons by
\begin{equation}
\begin{aligned}
 \varepsilon_{ja}
  &=\frac{\big|T_j^{(0)}(\hat{p}_a)-T_{j,\mathrm{ref}}^{(0)}(\hat{p}_a)\big|}
          {\big|T_{j,\mathrm{ref}}^{(0)}(\hat{p}_a)\big|},\\
 \varepsilon_{\rm avg}
  &=\frac{1}{3\times 10^5}\sum_{j=82}^{84}\sum_{a=1}^{10^5} \varepsilon_{ja},\qquad
 \varepsilon_{\max}=\max_{\substack{82\leq j\leq84\\ 1\leq a\leq 10^5}} \varepsilon_{ja} ,
\end{aligned}
\label{eq:sample-errors}
\end{equation}
where $|\cdot|$ denotes the complex modulus. The reference finite parts are nonzero at the sampled sites. The mean weights all three integrals and all probes equally, and the maximum is the largest error observed in this sample.

\subsection{Numerical results}
\label{sec:num-results}

\subsubsection{Convergence with Dirichlet data}
\begin{figure}[tb]
    \centering
    \includegraphics[width=\linewidth]{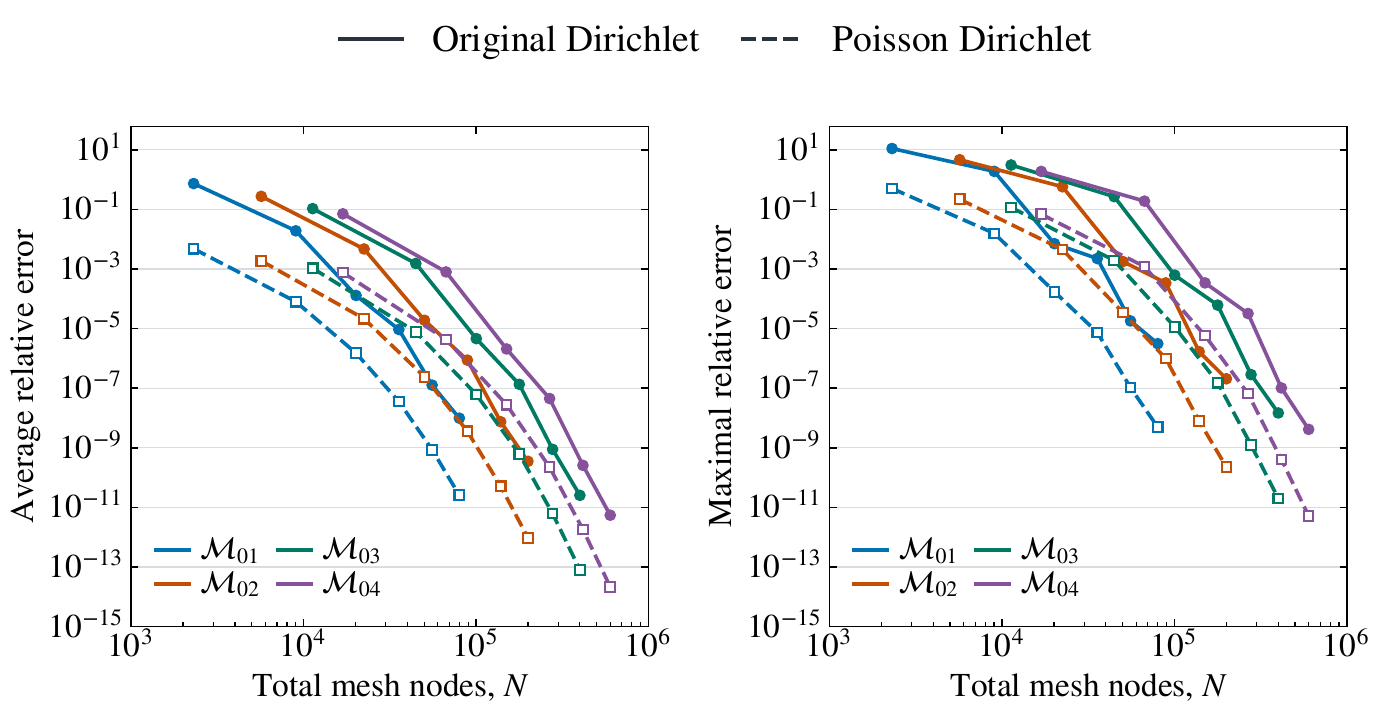}
    \caption{Dirichlet convergence for the three top-sector finite parts. The left and right panels show the average relative error $\varepsilon_{\rm avg}$ and the maximal relative error $\varepsilon_{\max}$ of Eq.~\eqref{eq:sample-errors}, respectively. Each curve connects $p=1,\ldots,6$ from left to right on a fixed mesh. Solid lines denote the original form and dashed lines the Poisson form.}
    \label{fig:dirichlet-convergence}
\end{figure}

We first study the convergence of the three top-sector finite parts $T_{82}^{(0)}$, $T_{83}^{(0)}$ and $T_{84}^{(0)}$ with full Dirichlet data. On each of the four meshes we increase the polynomial degree from $p=1$ to $p=6$, keeping the triangles fixed. Figure~\ref{fig:dirichlet-convergence} shows the average and maximal relative errors of Eq.~\eqref{eq:sample-errors} against the resulting number of nodes $N$ per scalar field. Both errors decrease at every step, and the Poisson form gives smaller errors than the original form at every degree on all four meshes.

\begin{figure}[t]
    \centering
    \includegraphics[width=\linewidth]{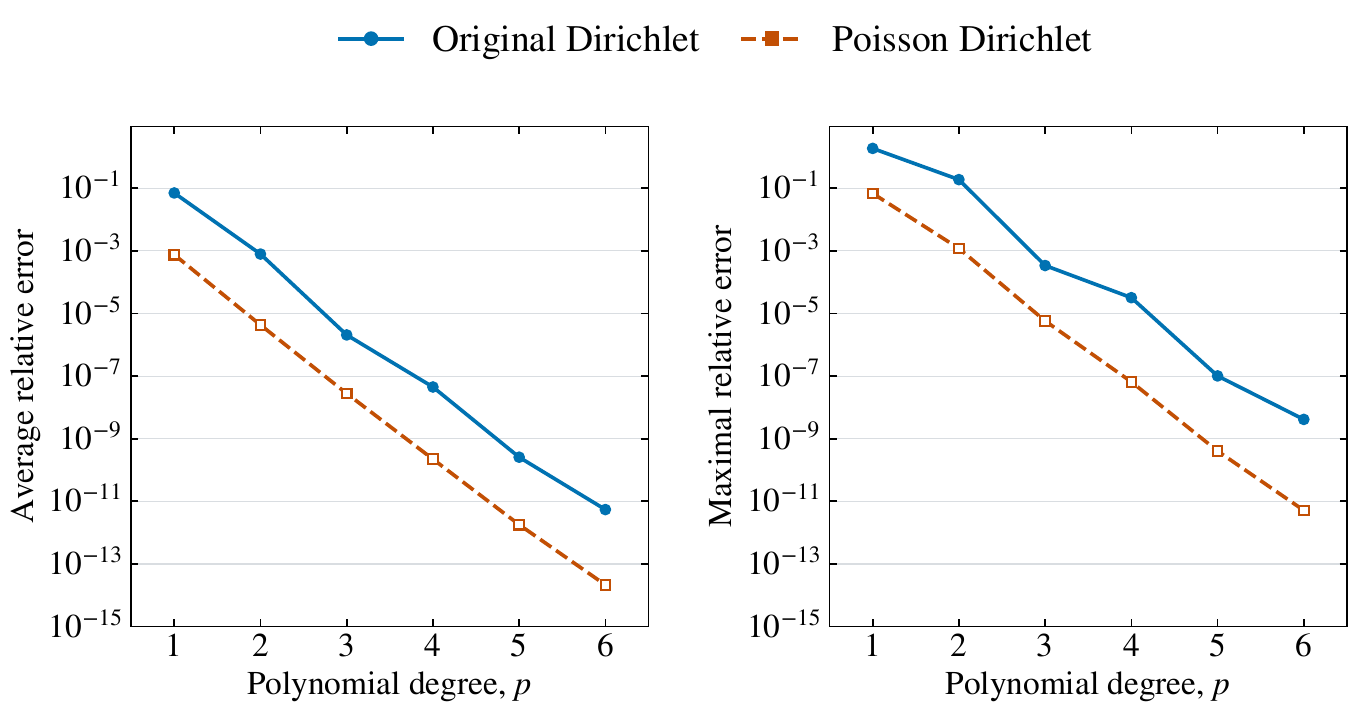}
    \caption{Average and maximal relative errors on $\mathcal M_{04}$ as functions of the polynomial degree $p$ for the original and Poisson forms with full Dirichlet data. The errors are evaluated for the physical finite parts at the $10^5$ probes of Section~\ref{sec:mesh}.}
    \label{fig:degree-convergence}
\end{figure}

Figure~\ref{fig:degree-convergence} shows the dependence on $p$ directly for the finest mesh, $\mathcal M_{04}$. Even on this mesh, the piecewise-linear approximation to the original fields has a maximal relative error of $1.88$. Increasing $p$ from one to six reduces the average relative error from $7.09\times10^{-2}$ to $5.45\times10^{-12}$ in the original form and from $7.55\times10^{-4}$ to $2.14\times10^{-14}$ in the Poisson form. In both cases the average error falls by more than ten orders of magnitude on the finest mesh.
The approximately linear decrease of the logarithm of the error with $p$ is consistent with exponential convergence over the six degrees studied. To quantify it, we fit the errors on each fixed mesh separately for the original and Poisson forms,
\begin{equation}
    \log_{10}\varepsilon_X(p)\simeq a_X-b_Xp,\qquad
    X\in\{\mathrm{avg},\mathrm{max}\}.
    \label{eq:degree-convergence-fit}
\end{equation}
We determine $a_X$ and $b_X$ by unweighted least squares over $p=1,\ldots,6$. Table~\ref{tab:rates} gives the fitted rates. For example, $b_{\rm avg}=2.11$ in the Poisson form on $\mathcal M_{04}$ corresponds to a reduction in the fitted average error by a factor of about $130$ for each unit increase in $p$. The maximal error decreases at a similar rate, $b_{\max}=2.06$. 
%
\begin{table}[tb]
    \centering
    \begin{tabular}{@{}lcccc@{}}
        \toprule
             & \multicolumn{2}{c}{Original Dirichlet} & \multicolumn{2}{c}{Poisson Dirichlet}\\
        \cmidrule(lr){2-3}\cmidrule(l){4-5}
        Mesh & $b_{\rm avg}$ & $b_{\max}$ & $b_{\rm avg}$ & $b_{\max}$\\
        \midrule
        $\mathcal{M}_{01}$ & 1.60 & 1.38 & 1.65 & 1.63 \\
        $\mathcal{M}_{02}$ & 1.81 & 1.54 & 1.86 & 1.82 \\
        $\mathcal{M}_{03}$ & 1.95 & 1.73 & 2.03 & 1.98 \\
        $\mathcal{M}_{04}$ & 2.05 & 1.80 & 2.11 & 2.06 \\
        \bottomrule
    \end{tabular}
    \caption{Exponential convergence rates of the average and maximal relative errors from Eq.~\eqref{eq:degree-convergence-fit}. Increasing $p$ by one reduces the fitted error by a factor of $10^{b_X}$ on the indicated mesh.}
    \label{tab:rates}
\end{table}

\subsubsection{Accuracy with single-seed Robin data}
\begin{figure}[tb]
    \centering
    \includegraphics[width=\linewidth]{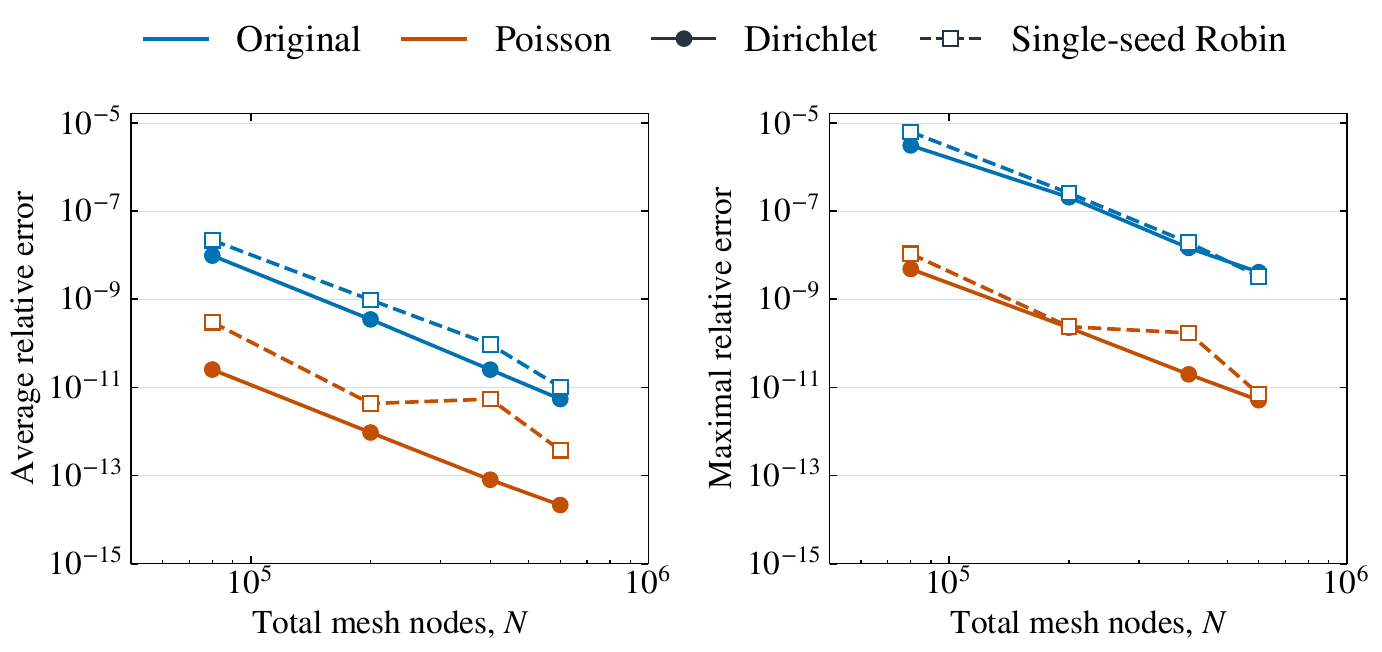}
    \caption{Average (left) and maximal (right) relative errors at $p=6$ for the original and Poisson forms. Circles denote full Dirichlet data and squares denote one Robin seed. The four points on each curve correspond to $\mathcal M_{01}$ through $\mathcal M_{04}$ in order of increasing $N$.}
    \label{fig:robin-accuracy}
\end{figure}

In Fig.~\ref{fig:robin-accuracy}, we fix $p=6$ and compare the full Dirichlet data with a single Robin seed on each mesh. On $\mathcal M_{04}$ the two boundary prescriptions give comparable maximal relative errors in both forms, although the Robin calculation requires input at only one of the 3,168 boundary nodes. 
In the original form, passing from the first variational form with Dirichlet data to the second with one Robin seed changes $\varepsilon_{\rm avg}$ from $5.45\times10^{-12}$ to $1.02\times10^{-11}$ and $\varepsilon_{\max}$ from $4.14\times10^{-9}$ to $3.34\times10^{-9}$. 
In the Poisson form, both boundary prescriptions use Eq.~\eqref{eq:poisson-weak}. 
The maximal relative errors are $5.14\times10^{-12}$ with full Dirichlet data and $7.15\times10^{-12}$ with one Robin seed. The average relative error increases from $2.14\times10^{-14}$ with full Dirichlet data to $3.76\times10^{-13}$ with one Robin seed.
All four calculations reach their smallest errors on $\mathcal M_{04}$, although the Poisson Robin average error increases slightly from $\mathcal M_{02}$ to $\mathcal M_{03}$.

\begin{figure}[t]
    \centering
    \includegraphics[width=\linewidth]{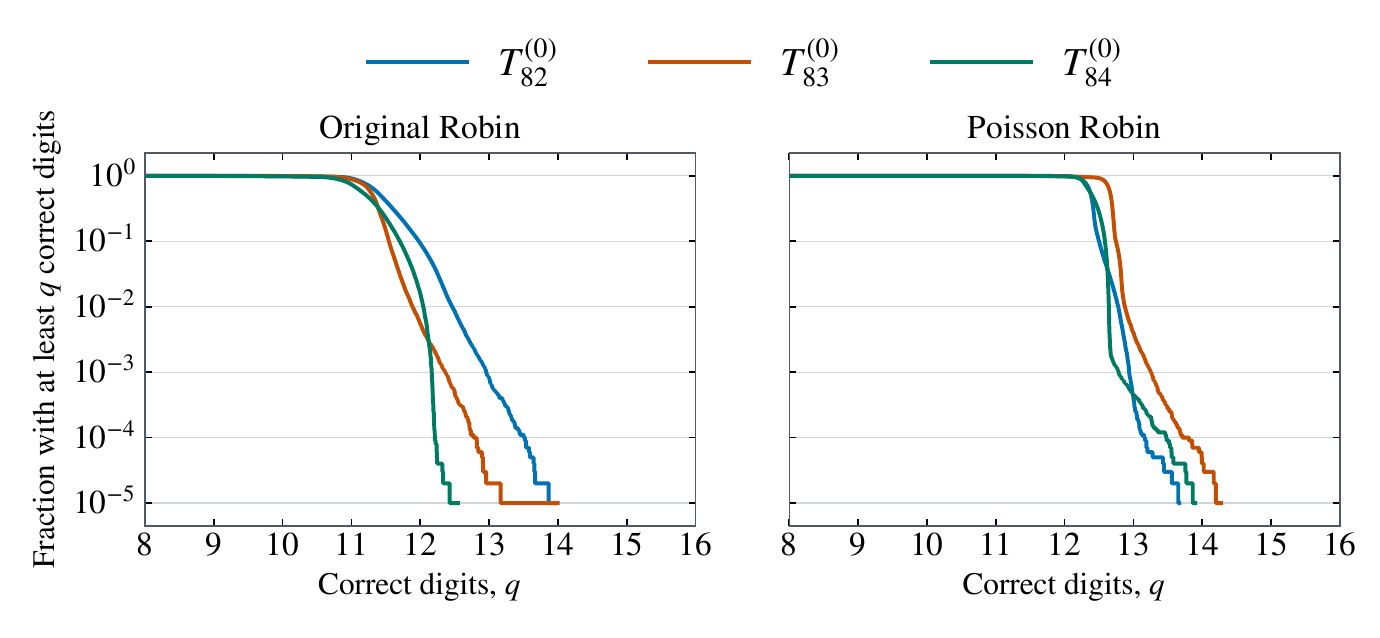}
    \caption{Fraction $F_j(q)$ of the $10^5$ probes attaining at least $q$ correct digits for each top-sector finite part on $\mathcal M_{04}$ at $p=6$ with one Robin seed. The left and right panels show the original and Poisson forms, respectively. A fraction of $10^{-5}$ corresponds to one probe.}
    \label{fig:robin-digits}
\end{figure}

To see how often each integral attains a given precision, we denote by $F_j(q)$ the fraction of probes $\hat{p}_a$ at which $\varepsilon_{ja}\leq10^{-q}$. Figure~\ref{fig:robin-digits} shows these fractions on $\mathcal M_{04}$ for the single-seed Robin calculation. 
In the original form, $T_{82}^{(0)}$, $T_{83}^{(0)}$ and $T_{84}^{(0)}$ reach at least 11 correct digits at $91.61\%$, $88.85\%$ and $74.24\%$ of the probes, respectively. In the Poisson form, the same three finite parts reach at least 12 correct digits at $99.66\%$, $98.79\%$ and $98.20\%$ of the probes, respectively.
The largest error in each calculation occurs for $T_{84}^{(0)}$ at an interior point in both forms.

\subsubsection{Runtime and memory usage}

We measure the cost of obtaining the global FEM solution for all 524 Laurent coefficients and the time required to evaluate it at sampled phase-space points.
Our \texttt{Python} implementation uses \texttt{NumPy} and \texttt{SciPy~1.13} and runs in double precision on an Apple M4 Pro CPU using a single numerical thread.\footnote{We note that the \texttt{Python} implementation is substantially faster than our \texttt{Mathematica} implementation.} We solve the reduced systems with the sparse LU solver \texttt{SuperLU}~\cite{Demmel1999SuperLU}. For each field requiring a solve, we use the factors for the initial solution and for two steps of iterative refinement as in Eq.~\eqref{eq:residual-increment}. The refined field then enters the sources of subsequent equations.

\begin{figure}[t]
    \centering
    \includegraphics[width=\linewidth]{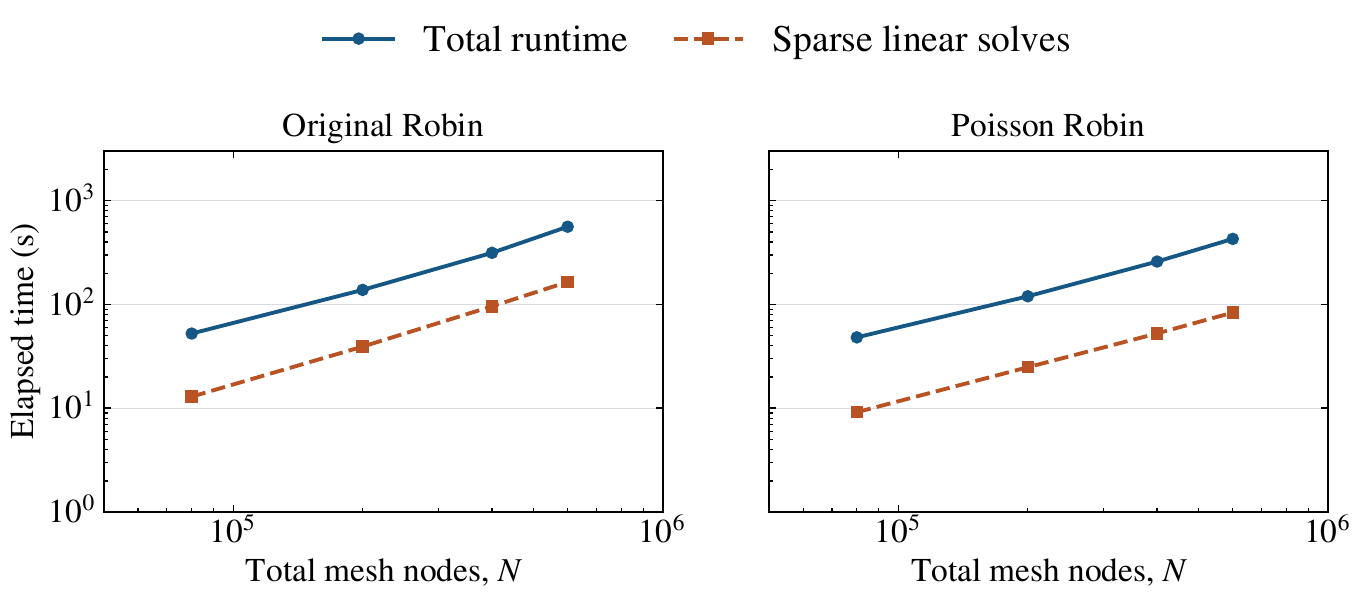}
    \caption{Total FEM runtime and time spent in sparse linear solves for the original (left) and Poisson (right) single-seed Robin computation of all 524 Laurent coefficients at $p=6$.
    Total runtime covers input, setup, assembly and solution through the final refined field, before export or probe evaluation. The sparse contribution includes factorization, the initial and correction solves, and the nodal updates.}
    \label{fig:runtime}
\end{figure}

\begin{figure}[t]
    \centering
    \includegraphics[width=.55\linewidth]{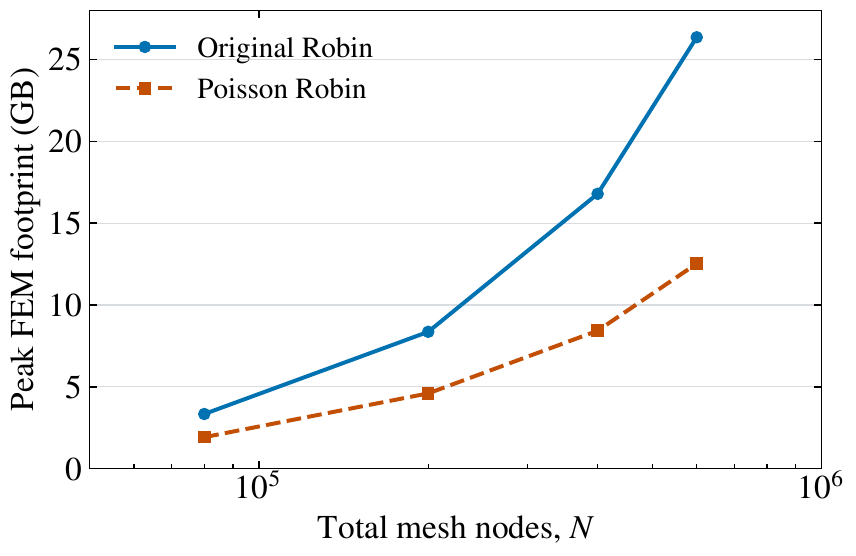}
    \caption{Peak process memory during the FEM computation for the single-seed Robin runs.}
    \label{fig:memory}
\end{figure}

Figure~\ref{fig:runtime} gives the runtime for the single-seed Robin calculations. From $\mathcal M_{01}$ to $\mathcal M_{04}$ the total time increases from $52.50$ to $561.06$~s in the original form and from $48.23$ to $428.52$~s in the Poisson form.
 On $\mathcal M_{04}$ the original form requires 20 sparse factorizations. In the Poisson form all 524 fields share the same stiffness matrix and the same prescribed node, so we factorize $K_{FF}$ only once. The time spent in sparse linear algebra falls from $165.01$ to $83.58$~s. At 600,013 nodes per scalar field, the peak memory during FEM construction also falls, from $26.36$ to $12.53$~GB as shown in Fig.~\ref{fig:memory}.

\begin{figure}[t]
    \centering
    \includegraphics[width=\linewidth]{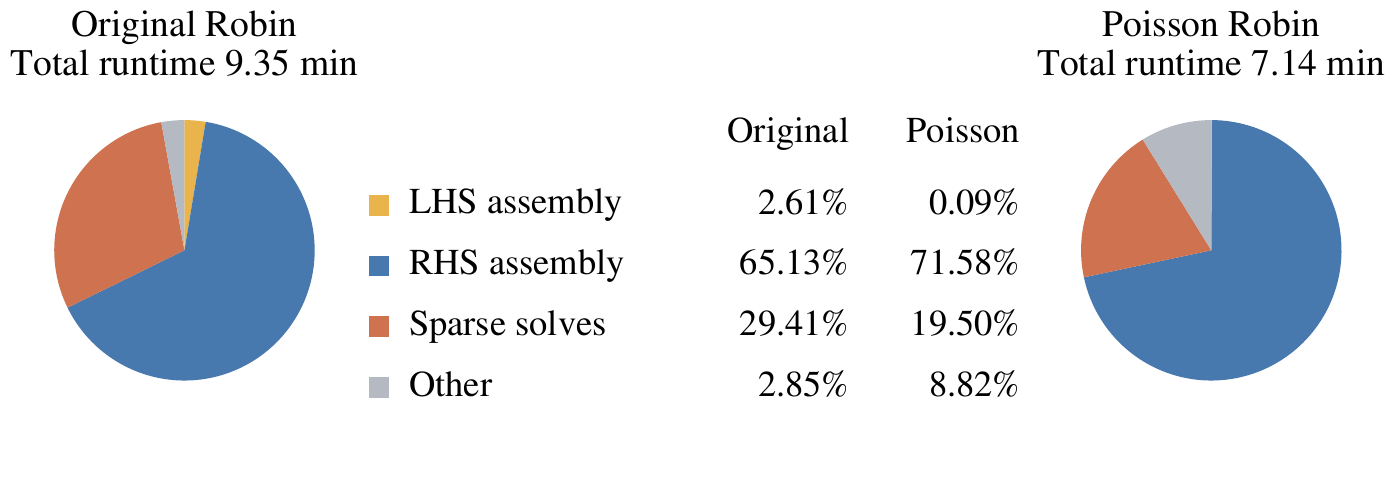}
    \caption{Runtime breakdown for the original (left) and Poisson (right) single-seed Robin computation on mesh $\mathcal M_{04}$ at $p=6$ in the \texttt{Python} implementation. The total runtime covers the FEM computation of all 524 Laurent coefficients on 600,013 nodes, from setup through the final refinement step. LHS denotes matrix assembly. RHS includes evaluating previously computed fields and DE sources, assembling the loads, and forming the residuals for both refinement steps. Sparse solves include factorization, the initial and iterative refinement solves, and the solution updates. Other includes input, setup, and remaining overhead.}
    \label{fig:budget}
\end{figure}

Figure~\ref{fig:budget} shows where the construction time is spent on $\mathcal M_{04}$. Evaluating the sources and assembling the loads takes $365.42$~s in the original form and $306.75$~s in the Poisson form. Although this time decreases, its share of the total rises from $65\%$ to $72\%$ as the linear solves become cheaper. This makes source evaluation and load assembly the main targets for further optimization. For these runs we balanced runtime and memory use on a laptop. 
A parallel implementation could distribute source evaluation and load assembly over mesh elements and use a parallel sparse solver for the resulting linear systems.

Once the global solution is available, we can evaluate the MIs throughout the mesh. We timed this evaluation for a batch of $10^5$ points on $\mathcal M_{04}$ after locating the containing triangles, preparing the nodal data and, for the Poisson fields, computing the factors $H_j(\hat{p}_a)$. The timed step includes interpolation and recovery of the physical values. It returns 21 complex numbers per point, the seven Laurent coefficients $k=-6,\ldots,0$ for each of the three top-sector MIs. 
Averaged over the two single-seed Robin runs, the time per phase-space point to evaluate all 21 Laurent coefficients of the three top-sector MIs is
\begin{equation}
    t_{\rm eval} \simeq 1.65 \times 10^{-6}\,\mathrm{s}.
    \label{eq:probe-timing}
\end{equation}

\FloatBarrier

\section{Conclusions}
\label{sec:conclusions}

In this work, we have developed an efficient $hp$-FEM framework for computing Feynman integrals to high precision throughout a multi-dimensional region of phase space, using the MI values at a single boundary point as input.
Both the second-order PDEs~\cite{Chen:2026pyw} and the Robin boundary condition are constructed from the first-order DEs in any chosen MI basis.
The global solve determines the MI values at the remaining boundary points and throughout the interior of the domain.
For solutions analytic in a neighbourhood of each element, the polynomial approximation error decreases exponentially with increasing degree $p$ on a fixed mesh.
When the homogeneous solutions of the first-order DEs are known and easy to evaluate, the Poisson form uses a common stiffness matrix for the Laplacian.

As an application, we consider a planar three-loop four-point ladder family with two off-shell legs, which enters the virtual N$^3$LO QCD corrections to diboson production.
We have computed all 84 MIs in this family as Laurent series in the dimensional regulator $\epsilon$, determining 524 coefficients in total.
With full Dirichlet data, we observe exponential convergence with increasing degree $p$ in both the original and Poisson forms.
On the finest mesh at $p=6$, the single-seed Robin and full Dirichlet computations yield comparable maximal relative errors in both forms.
For the single-seed Robin computation in Poisson form, the finite part of each of the three top-sector MIs agrees with the corresponding analytic result to at least twelve digits at more than $98\%$ of the $10^5$ sampled points.

Our finite element framework efficiently solves the second-order PDEs for multi-loop Feynman integrals over a multi-dimensional phase space region with a single boundary seed, providing a high-precision global solution for future higher-order calculations in collider phenomenology.

\section*{Acknowledgements}
The authors acknowledge ChatGPT for computational engineering assistance on code extension and optimization. 
H.~Z. is funded by the European Union under the Marie Sk{\l}odowska-Curie Actions (MSCA) grant 101202083 -- ``HINOVA''.
X.~C. is supported by the Swiss National Science Foundation (SNSF) under contract 200020$\_$219367 and partly by the UZH Postdoc Grant No.~[FK-25-104].

\bibliographystyle{JHEP}
\bibliography{ref}

\providecommand{\href}[2]{#2}\begingroup\raggedright\begin{thebibliography}{10}

\bibitem{Chen:2026pyw}
X.~Chen and H.~Zhang, \emph{{Feynman Integrals Meet Second-Order Partial
  Differential Equations}},  \href{https://arxiv.org/abs/2607.18406}{{\ttfamily
  2607.18406}}.

\bibitem{Kotikov:1990kg}
A.V.~Kotikov, \emph{{Differential equations method: New technique for massive
  Feynman diagrams calculation}},
  \href{https://doi.org/10.1016/0370-2693(91)90413-K}{\emph{Phys. Lett. B}
  {\bfseries 254} (1991) 158}.

\bibitem{Remiddi:1997ny}
E.~Remiddi, \emph{{Differential equations for Feynman graph amplitudes}},
  \href{https://doi.org/10.1007/BF03185566}{\emph{Nuovo Cim. A} {\bfseries 110}
  (1997) 1435} [\href{https://arxiv.org/abs/hep-th/9711188}{{\ttfamily
  hep-th/9711188}}].

\bibitem{Gehrmann:1999as}
T.~Gehrmann and E.~Remiddi, \emph{{Differential equations for two-loop
  four-point functions}},
  \href{https://doi.org/10.1016/S0550-3213(00)00223-6}{\emph{Nucl. Phys. B}
  {\bfseries 580} (2000) 485}
  [\href{https://arxiv.org/abs/hep-ph/9912329}{{\ttfamily hep-ph/9912329}}].

\bibitem{Henn:2013pwa}
J.M.~Henn, \emph{{Multiloop integrals in dimensional regularization made
  simple}}, \href{https://doi.org/10.1103/PhysRevLett.110.251601}{\emph{Phys.
  Rev. Lett.} {\bfseries 110} (2013) 251601}
  [\href{https://arxiv.org/abs/1304.1806}{{\ttfamily 1304.1806}}].

\bibitem{Caola:2020dfu}
F.~Caola, A.~Von~Manteuffel and L.~Tancredi, \emph{{Diphoton Amplitudes in
  Three-Loop Quantum Chromodynamics}},
  \href{https://doi.org/10.1103/PhysRevLett.126.112004}{\emph{Phys. Rev. Lett.}
  {\bfseries 126} (2021) 112004}
  [\href{https://arxiv.org/abs/2011.13946}{{\ttfamily 2011.13946}}].

\bibitem{Bargiela:2021wuy}
P.~Bargiela, F.~Caola, A.~von Manteuffel and L.~Tancredi, \emph{{Three-loop
  helicity amplitudes for diphoton production in gluon fusion}},
  \href{https://doi.org/10.1007/JHEP02(2022)153}{\emph{JHEP} {\bfseries 02}
  (2022) 153} [\href{https://arxiv.org/abs/2111.13595}{{\ttfamily
  2111.13595}}].

\bibitem{Gehrmann:2024tds}
T.~Gehrmann, J.~Henn, P.~Jakub{\v{c}}{\'\i}k, J.~Lim, C.C.~Mella, N.~Syrrakos
  et~al., \emph{{Graded transcendental functions: an application to four-point
  amplitudes with one off-shell leg}},
  \href{https://doi.org/10.1007/JHEP12(2024)215}{\emph{JHEP} {\bfseries 12}
  (2024) 215} [\href{https://arxiv.org/abs/2410.19088}{{\ttfamily
  2410.19088}}].

\bibitem{Chicherin:2018old}
D.~Chicherin, T.~Gehrmann, J.M.~Henn, P.~Wasser, Y.~Zhang and S.~Zoia,
  \emph{{All Master Integrals for Three-Jet Production at
  Next-to-Next-to-Leading Order}},
  \href{https://doi.org/10.1103/PhysRevLett.123.041603}{\emph{Phys. Rev. Lett.}
  {\bfseries 123} (2019) 041603}
  [\href{https://arxiv.org/abs/1812.11160}{{\ttfamily 1812.11160}}].

\bibitem{Abreu:2018zmy}
S.~Abreu, J.~Dormans, F.~Febres~Cordero, H.~Ita and B.~Page, \emph{{Analytic
  Form of Planar Two-Loop Five-Gluon Scattering Amplitudes in QCD}},
  \href{https://doi.org/10.1103/PhysRevLett.122.082002}{\emph{Phys. Rev. Lett.}
  {\bfseries 122} (2019) 082002}
  [\href{https://arxiv.org/abs/1812.04586}{{\ttfamily 1812.04586}}].

\bibitem{Badger:2019djh}
S.~Badger, D.~Chicherin, T.~Gehrmann, G.~Heinrich, J.M.~Henn, T.~Peraro et~al.,
  \emph{{Analytic form of the full two-loop five-gluon all-plus helicity
  amplitude}},
  \href{https://doi.org/10.1103/PhysRevLett.123.071601}{\emph{Phys. Rev. Lett.}
  {\bfseries 123} (2019) 071601}
  [\href{https://arxiv.org/abs/1905.03733}{{\ttfamily 1905.03733}}].

\bibitem{Abreu:2023rco}
S.~Abreu, D.~Chicherin, H.~Ita, B.~Page, V.~Sotnikov, W.~Tschernow et~al.,
  \emph{{All Two-Loop Feynman Integrals for Five-Point One-Mass Scattering}},
  \href{https://doi.org/10.1103/PhysRevLett.132.141601}{\emph{Phys. Rev. Lett.}
  {\bfseries 132} (2024) 141601}
  [\href{https://arxiv.org/abs/2306.15431}{{\ttfamily 2306.15431}}].

\bibitem{Liu:2024ont}
Y.~Liu, A.~Matija{\v{s}}i{\'c}, J.~Miczajka, Y.~Xu, Y.~Xu and Y.~Zhang,
  \emph{{Analytic computation of three-loop five-point Feynman integrals}},
  \href{https://doi.org/10.1103/qrk2-cym5}{\emph{Phys. Rev. D} {\bfseries 112}
  (2025) 016021} [\href{https://arxiv.org/abs/2411.18697}{{\ttfamily
  2411.18697}}].

\bibitem{Chicherin:2025mvc}
D.~Chicherin, Y.~Wu, Z.~Wu, Y.~Xu, S.-Q.~Zhang and Y.~Zhang, \emph{{Complete
  computation of all three-loop five-point massless planar integrals}},
  \href{https://arxiv.org/abs/2512.17330}{{\ttfamily 2512.17330}}.

\bibitem{Henn:2024ngj}
J.M.~Henn, A.~Matija{\v{s}}i{\'c}, J.~Miczajka, T.~Peraro, Y.~Xu and Y.~Zhang,
  \emph{{A computation of two-loop six-point Feynman integrals in dimensional
  regularization}}, \href{https://doi.org/10.1007/JHEP08(2024)027}{\emph{JHEP}
  {\bfseries 08} (2024) 027}
  [\href{https://arxiv.org/abs/2403.19742}{{\ttfamily 2403.19742}}].

\bibitem{Abreu:2024fei}
S.~Abreu, P.F.~Monni, B.~Page and J.~Usovitsch, \emph{{Planar six-point Feynman
  integrals for four-dimensional gauge theories}},
  \href{https://doi.org/10.1007/JHEP06(2025)112}{\emph{JHEP} {\bfseries 06}
  (2025) 112} [\href{https://arxiv.org/abs/2412.19884}{{\ttfamily
  2412.19884}}].

\bibitem{Henn:2025xrc}
J.~Henn, A.~Matija{\v{s}}i{\'c}, J.~Miczajka, T.~Peraro, Y.~Xu and Y.~Zhang,
  \emph{{Complete Function Space for Planar Two-Loop Six-Particle Scattering
  Amplitudes}}, \href{https://doi.org/10.1103/zhzd-tj9p}{\emph{Phys. Rev.
  Lett.} {\bfseries 135} (2025) 031601}
  [\href{https://arxiv.org/abs/2501.01847}{{\ttfamily 2501.01847}}].

\bibitem{Liu:2026hdp}
Y.~Liu, A.~Matija{\v{s}}i{\'c}, T.~Peraro, Y.~Xu, Z.~Yang and Y.~Zhang,
  \emph{{Two-loop Six-point Planar Massless Feynman Integrals to Higher
  $\epsilon$ Orders}},  \href{https://arxiv.org/abs/2603.16831}{{\ttfamily
  2603.16831}}.

\bibitem{Chen:2026jxf}
X.~Chen, D.~Chicherin, E.~Fox, N.~Glover, M.~Marcoli, V.~Sotnikov et~al.,
  \emph{{Four-Jet Rate in Electron-Positron Annihilation at Order
  $\alpha_s^4$}}, \href{https://doi.org/10.1103/xxg6-yd47}{\emph{Phys. Rev.
  Lett.} {\bfseries 136} (2026) 251901}
  [\href{https://arxiv.org/abs/2602.18185}{{\ttfamily 2602.18185}}].

\bibitem{Buccioni:2026zva}
F.~Buccioni, C.~Nega, B.~Sauer, L.~Tancredi and F.J.~Wagner, \emph{{Analytic
  two-loop corrections to top-quark pair production at hadron colliders}},
  \href{https://arxiv.org/abs/2610.32543}{{\ttfamily 2610.32543}}.

\bibitem{Chen:2022mre}
X.~Chen, X.~Guan, C.-Q.~He, Z.~Li, X.~Liu and Y.-Q.~Ma, \emph{{Complete
  two-loop unrenormalized electroweak corrections to e+e-{\textrightarrow}HZ}},
  \href{https://doi.org/10.1103/5ssz-gr6j}{\emph{Phys. Rev. D} {\bfseries 114}
  (2026) 013003} [\href{https://arxiv.org/abs/2209.14953}{{\ttfamily
  2209.14953}}].

\bibitem{Armadillo:2022bgm}
T.~Armadillo, R.~Bonciani, S.~Devoto, N.~Rana and A.~Vicini, \emph{{Two-loop
  mixed QCD-EW corrections to neutral current Drell-Yan}},
  \href{https://doi.org/10.1007/JHEP05(2022)072}{\emph{JHEP} {\bfseries 05}
  (2022) 072} [\href{https://arxiv.org/abs/2201.01754}{{\ttfamily
  2201.01754}}].

\bibitem{Armadillo:2024nwk}
T.~Armadillo, R.~Bonciani, S.~Devoto, N.~Rana and A.~Vicini, \emph{{Two-loop
  mixed QCD-EW corrections to charged current Drell-Yan}},
  \href{https://doi.org/10.1007/JHEP07(2024)265}{\emph{JHEP} {\bfseries 07}
  (2024) 265} [\href{https://arxiv.org/abs/2405.00612}{{\ttfamily
  2405.00612}}].

\bibitem{Bi:2023bnq}
H.-Y.~Bi, L.-H.~Huang, R.-J.~Huang, Y.-Q.~Ma and H.-M.~Yu, \emph{{Electroweak
  Corrections to Double Higgs Production at the LHC}},
  \href{https://doi.org/10.22323/1.478.0120}{\emph{Phys. Rev. Lett.} {\bfseries
  132} (2024) 231802} [\href{https://arxiv.org/abs/2311.16963}{{\ttfamily
  2311.16963}}].

\bibitem{Davies:2026wbx}
J.~Davies, K.~Sch{\"o}nwald, M.~Steinhauser and H.~Zhang, \emph{{Analytic
  next-to-leading order electroweak corrections to Higgs boson pair production
  at high energies}},
  \href{https://doi.org/10.1007/JHEP10(2026)076}{\emph{JHEP} {\bfseries 10}
  (2026) 076} [\href{https://arxiv.org/abs/2603.08789}{{\ttfamily
  2603.08789}}].

\bibitem{FCC:2025lpp}
{\scshape FCC} collaboration, \emph{{Future Circular Collider Feasibility Study
  Report: Volume 1, Physics, Experiments, Detectors}},
  \href{https://doi.org/10.1140/epjc/s10052-025-15077-x}{\emph{Eur. Phys. J. C}
  {\bfseries 85} (2025) 1468}
  [\href{https://arxiv.org/abs/2505.00272}{{\ttfamily 2505.00272}}].

\bibitem{CEPCStudyGroup:2018ghi}
{\scshape CEPC Study Group} collaboration, \emph{{CEPC Conceptual Design
  Report: Volume 2 - Physics {\&} Detector}},
  \href{https://arxiv.org/abs/1811.10545}{{\ttfamily 1811.10545}}.

\bibitem{Liu:2017jxz}
X.~Liu, Y.-Q.~Ma and C.-Y.~Wang, \emph{{A Systematic and Efficient Method to
  Compute Multi-loop Master Integrals}},
  \href{https://doi.org/10.1016/j.physletb.2018.02.026}{\emph{Phys. Lett. B}
  {\bfseries 779} (2018) 353}
  [\href{https://arxiv.org/abs/1711.09572}{{\ttfamily 1711.09572}}].

\bibitem{Liu:2022chg}
X.~Liu and Y.-Q.~Ma, \emph{{AMFlow: A Mathematica package for Feynman integrals
  computation via auxiliary mass flow}},
  \href{https://doi.org/10.1016/j.cpc.2022.108565}{\emph{Comput. Phys. Commun.}
  {\bfseries 283} (2023) 108565}
  [\href{https://arxiv.org/abs/2201.11669}{{\ttfamily 2201.11669}}].

\bibitem{Huang:2026rjb}
R.-J.~Huang, X.~Liu and Y.-Q.~Ma, \emph{{AMFlow 2.0: significant algorithmic
  and software improvements for Feynman integral evaluation}},
  \href{https://arxiv.org/abs/2607.08477}{{\ttfamily 2607.08477}}.

\bibitem{Hidding:2020ytt}
M.~Hidding, \emph{{DiffExp, a Mathematica package for computing Feynman
  integrals in terms of one-dimensional series expansions}},
  \href{https://doi.org/10.1016/j.cpc.2021.108125}{\emph{Comput. Phys. Commun.}
  {\bfseries 269} (2021) 108125}
  [\href{https://arxiv.org/abs/2006.05510}{{\ttfamily 2006.05510}}].

\bibitem{Armadillo:2022ugh}
T.~Armadillo, R.~Bonciani, S.~Devoto, N.~Rana and A.~Vicini, \emph{{Evaluation
  of Feynman integrals with arbitrary complex masses via series expansions}},
  \href{https://doi.org/10.1016/j.cpc.2022.108545}{\emph{Comput. Phys. Commun.}
  {\bfseries 282} (2023) 108545}
  [\href{https://arxiv.org/abs/2205.03345}{{\ttfamily 2205.03345}}].

\bibitem{Prisco:2025wqs}
R.M.~Prisco, J.~Ronca and F.~Tramontano, \emph{{LINE: Loop Integrals Numerical
  Evaluation}}, \href{https://doi.org/10.1007/JHEP07(2025)219}{\emph{JHEP}
  {\bfseries 07} (2025) 219}
  [\href{https://arxiv.org/abs/2501.01943}{{\ttfamily 2501.01943}}].

\bibitem{Lee:2017qql}
R.N.~Lee, A.V.~Smirnov and V.A.~Smirnov, \emph{{Solving differential equations
  for Feynman integrals by expansions near singular points}},
  \href{https://doi.org/10.1007/JHEP03(2018)008}{\emph{JHEP} {\bfseries 03}
  (2018) 008} [\href{https://arxiv.org/abs/1709.07525}{{\ttfamily
  1709.07525}}].

\bibitem{Moriello:2019yhu}
F.~Moriello, \emph{{Generalised power series expansions for the elliptic planar
  families of Higgs + jet production at two loops}},
  \href{https://doi.org/10.1007/JHEP01(2020)150}{\emph{JHEP} {\bfseries 01}
  (2020) 150} [\href{https://arxiv.org/abs/1907.13234}{{\ttfamily
  1907.13234}}].

\bibitem{Fael:2021kyg}
M.~Fael, F.~Lange, K.~Sch{\"o}nwald and M.~Steinhauser, \emph{{A semi-analytic
  method to compute Feynman integrals applied to four-loop corrections to the $
  \overline{\mathrm{MS}} $-pole quark mass relation}},
  \href{https://doi.org/10.1007/JHEP09(2021)152}{\emph{JHEP} {\bfseries 09}
  (2021) 152} [\href{https://arxiv.org/abs/2106.05296}{{\ttfamily
  2106.05296}}].

\bibitem{Baur:2026zlw}
G.~Baur and C.~Duhr, \emph{{IterInt: Evaluating iterated integrals via
  differential equations}},  \href{https://arxiv.org/abs/2606.02744}{{\ttfamily
  2606.02744}}.

\bibitem{PetitRosas:2025xhm}
P.~Petit~Ros{\`a}s and W.J.~Torres~Bobadilla, \emph{{Fast evaluation of Feynman
  integrals for Monte Carlo generators}},
  \href{https://doi.org/10.1007/JHEP09(2025)210}{\emph{JHEP} {\bfseries 09}
  (2025) 210} [\href{https://arxiv.org/abs/2507.12548}{{\ttfamily
  2507.12548}}].

\bibitem{Czakon:2026tog}
M.~Czakon and L.~Tancredi, \emph{{Solution of Canonical Differential Equations
  for Integrals on Arbitrary Geometries}},
  \href{https://arxiv.org/abs/2606.30354}{{\ttfamily 2606.30354}}.

\bibitem{Liu:2026cpf}
Y.~Liu and Y.~Zhang, \emph{{CHESS: CHEbyshev pSeudo-Spectral transport for
  Feynman integral differential equations}},
  \href{https://arxiv.org/abs/2606.26691}{{\ttfamily 2606.26691}}.

\bibitem{Abreu:2026vxw}
S.~Abreu, A.~Guerreiro and B.~Page, \emph{{Chebyshev Approximations of Feynman
  Integrals for Collider Physics}},
  \href{https://arxiv.org/abs/2607.02411}{{\ttfamily 2607.02411}}.

\bibitem{Courant1943}
R.~Courant, \emph{Variational methods for the solution of problems of
  equilibrium and vibrations},
  \href{https://doi.org/10.1090/S0002-9904-1943-07818-4}{\emph{Bull. Amer.
  Math. Soc.} {\bfseries 49} (1943) 1}.

\bibitem{FixStrang1969}
G.~Fix and G.~Strang, \emph{Fourier analysis of the finite element method in
  {Ritz--Galerkin} theory},
  \href{https://doi.org/10.1002/sapm1969483265}{\emph{Stud. Appl. Math.}
  {\bfseries 48} (1969) 265}.

\bibitem{FEMbook}
P.G.~Ciarlet, \emph{The Finite Element Method for Elliptic Problems}, Society
  for Industrial and Applied Mathematics (2002),
  \href{https://doi.org/10.1137/1.9780898719208}{10.1137/1.9780898719208}.

\bibitem{GuoBabuska1986a}
B.Q.~Guo and I.~Babu\v{s}ka, \emph{The $h$-$p$ version of the finite element
  method. part 1: The basic approximation results},
  \href{https://doi.org/10.1007/BF00298636}{\emph{Computational Mechanics}
  {\bfseries 1} (1986) 21}.

\bibitem{FaustmannMarcatiMelenkSchwab2023}
M.~Faustmann, C.~Marcati, J.M.~Melenk and C.~Schwab, \emph{Exponential
  convergence of {$hp$}-{FEM} for the integral fractional {Laplacian} in
  polygons}, \href{https://doi.org/10.1137/22M152493X}{\emph{SIAM J. Numer.
  Anal.} {\bfseries 61} (2023) 2601}.

\bibitem{Long:2024bmi}
M.-M.~Long, \emph{{Three-loop ladder diagrams with two off-shell legs}},
  \href{https://doi.org/10.1007/JHEP01(2025)018}{\emph{JHEP} {\bfseries 01}
  (2025) 018} [\href{https://arxiv.org/abs/2410.15431}{{\ttfamily
  2410.15431}}].

\bibitem{CaiLazarovManteuffelMcCormick1994}
Z.~Cai, R.~Lazarov, T.A.~Manteuffel and S.F.~McCormick, \emph{First-order
  system least squares for second-order partial differential equations: Part
  {I}}, \href{https://doi.org/10.1137/0731091}{\emph{SIAM J. Numer. Anal.}
  {\bfseries 31} (1994) 1785}.

\bibitem{Laporta:2004rb}
S.~Laporta and E.~Remiddi, \emph{{Analytic treatment of the two loop equal mass
  sunrise graph}},
  \href{https://doi.org/10.1016/j.nuclphysb.2004.10.044}{\emph{Nucl. Phys. B}
  {\bfseries 704} (2005) 349}
  [\href{https://arxiv.org/abs/hep-ph/0406160}{{\ttfamily hep-ph/0406160}}].

\bibitem{Argeri:2014qva}
M.~Argeri, S.~Di~Vita, P.~Mastrolia, E.~Mirabella, J.~Schlenk, U.~Schubert
  et~al., \emph{{Magnus and Dyson Series for Master Integrals}},
  \href{https://doi.org/10.1007/JHEP03(2014)082}{\emph{JHEP} {\bfseries 03}
  (2014) 082} [\href{https://arxiv.org/abs/1401.2979}{{\ttfamily 1401.2979}}].

\bibitem{Silvester1970}
P.~Silvester, \emph{Symmetric quadrature formulae for simplexes},
  \href{https://doi.org/10.1090/S0025-5718-1970-0258283-6}{\emph{Math. Comp.}
  {\bfseries 24} (1970) 95}.

\bibitem{Duffy1982}
M.G.~Duffy, \emph{Quadrature over a pyramid or cube of integrands with a
  singularity at a vertex}, \href{https://doi.org/10.1137/0719090}{\emph{SIAM
  J. Numer. Anal.} {\bfseries 19} (1982) 1260}.

\bibitem{Ainsworth2011}
M.~Ainsworth, G.~Andriamaro and O.~Davydov, \emph{{Bernstein--B{\'e}zier}
  finite elements of arbitrary order and optimal assembly procedures},
  \href{https://doi.org/10.1137/11082539X}{\emph{SIAM J. Sci. Comput.}
  {\bfseries 33} (2011) 3087}.

\bibitem{GolubWelsch1969}
G.H.~Golub and J.H.~Welsch, \emph{Calculation of {Gauss} quadrature rules},
  \href{https://doi.org/10.1090/S0025-5718-69-99647-1}{\emph{Math. Comp.}
  {\bfseries 23} (1969) 221}.

\bibitem{FoxHuskeyWilkinson1948}
L.~Fox, H.D.~Huskey and J.H.~Wilkinson, \emph{Notes on the solution of
  algebraic linear simultaneous equations},
  \href{https://doi.org/10.1093/qjmam/1.1.149}{\emph{Quart. J. Mech. Appl.
  Math.} {\bfseries 1} (1948) 149}.

\bibitem{Skeel1980}
R.D.~Skeel, \emph{Iterative refinement implies numerical stability for
  {Gaussian} elimination},
  \href{https://doi.org/10.1090/S0025-5718-1980-0572859-4}{\emph{Math. Comp.}
  {\bfseries 35} (1980) 817}.

\bibitem{Marzucca:2023gto}
R.~Marzucca, A.J.~McLeod, B.~Page, S.~P{\"o}gel and S.~Weinzierl, \emph{{Genus
  drop in hyperelliptic Feynman integrals}},
  \href{https://doi.org/10.1103/PhysRevD.109.L031901}{\emph{Phys. Rev. D}
  {\bfseries 109} (2024) L031901}
  [\href{https://arxiv.org/abs/2307.11497}{{\ttfamily 2307.11497}}].

\bibitem{Davies:2025wke}
J.~Davies, K.~Sch{\"o}nwald, M.~Steinhauser and H.~Zhang, \emph{{Analytic
  next-to-leading order Yukawa and Higgs boson self-coupling corrections to gg
  {\textrightarrow} HH at high energies}},
  \href{https://doi.org/10.1007/JHEP04(2025)193}{\emph{JHEP} {\bfseries 04}
  (2025) 193} [\href{https://arxiv.org/abs/2501.17920}{{\ttfamily
  2501.17920}}].

\bibitem{Zhang:2024fcu}
H.~Zhang, \emph{{Massive two-loop four-point Feynman integrals at high energies
  with AsyInt}}, \href{https://doi.org/10.1007/JHEP09(2024)069}{\emph{JHEP}
  {\bfseries 09} (2024) 069}
  [\href{https://arxiv.org/abs/2407.12107}{{\ttfamily 2407.12107}}].

\bibitem{HammerMarloweStroud1956}
P.C.~Hammer, O.J.~Marlowe and A.H.~Stroud, \emph{Numerical integration over
  simplexes and cones},
  \href{https://doi.org/10.1090/S0025-5718-1956-0086389-6}{\emph{Math. Tables
  Aids Comput.} {\bfseries 10} (1956) 130}.

\bibitem{Demmel1999SuperLU}
J.W.~Demmel, S.C.~Eisenstat, J.R.~Gilbert, X.S.~Li and J.W.H.~Liu, \emph{A
  supernodal approach to sparse partial pivoting},
  \href{https://doi.org/10.1137/S0895479895291765}{\emph{SIAM J. Matrix Anal.
  Appl.} {\bfseries 20} (1999) 720}.

\end{thebibliography}\endgroup

\end{document}